\documentclass[twocolumn]{aastex6}
\usepackage{graphicx}
\usepackage{amssymb,amsfonts,amsmath,amstext,amsgen,amsopn,amsxtra,indentfirst,times,longtable}

\begin{document}


\title{The Oxygen Fugacity Gradient of Rocky Worlds}

\author{Meng Tian\altaffilmark{1,2}}
\author{Kevin Heng\altaffilmark{1,2,3,4}}
\author{Fabrice Gaillard\altaffilmark{5}}
\author{Marie-Louise Lykke Nielsen\altaffilmark{1,2}}
\author{Stephen J. Mojzsis\altaffilmark{6,7,8}}
\altaffiltext{1}{Faculty of Physics, Ludwig Maximilian University, Scheinerstrasse 1, D-81679, Munich, Bavaria, Germany. \\ Emails: Meng.Tian@physik.lmu.de, Kevin.Heng@physik.lmu.de}
\altaffiltext{2}{Munich Center for Geoastronomy, Ludwig Maximilian University, Theresienstrasse 41, D-80333, Munich, Bavaria, Germany}
\altaffiltext{3}{Department of Physics \& Astronomy, University College London, Gower St, London, WC1E 6BT, United Kingdom}
\altaffiltext{4}{Astronomy \& Astrophysics Group, Department of Physics, University of Warwick, Coventry CV4 7AL, United Kingdom}
\altaffiltext{5}{Institut des Sciences de la Terre d’Orl\'{e}ans, CNRS/Universit\'{e} d’Orl\'{e}ans/BRGM, Orl\'{e}ans, France}
\altaffiltext{6}{Bavarian Geoinstitute (BGI), University of Bayreuth, Universit\"{a}tsstrasse 30, D-95447, Bayreuth, Bavaria, Germany}
\altaffiltext{7}{Research Center for Astronomy and Earth Sciences (CSFK), MTA Center of Excellence, Konkoly Thege Miklos u. 15-17, H-1121, Budapest, Hungary}
\altaffiltext{8}{Department of Earth Science, University of Colorado, 2200 Colorado Avenue, UCB 399, 80309, Boulder, Colorado, USA}

\begin{abstract}
Oxygen fugacity is a key controlling parameter in rocky bodies (Solar system planets and moons, and exoplanets), as it describes the oxidation state of their mantles and how this is chemically expressed as secondary or hybrid atmospheres.  Yet, several fundamental aspects of its theoretical behavior have received insufficient attention in the exoplanet literature, which we elucidate using a toy model consisting only of iron and oxygen.  Our toy model has two components: a structure model (for computing temperatures and pressures across the rocky body) and a thermodynamic model.  Generally, temperature and pressure gradients exist across a mantle.  Since the partitioning of oxygen between ferrous and ferric iron depends on temperature and pressure, a gradient of oxygen fugacity must exist across any mantle.  Our fast, semi-analytical thermodynamic model is able to reproduce the oxygen fugacity gradients across the mantles of Earth, Mars and the Moon.  By combining our toy model with atmospheric escape models of sub-Neptunes, we reduce the combined model to having essentially only one free parameter: the core mass fraction.  Given the core mass fraction, the oxygen fugacity gradients across the mantles of our synthetic sub-Neptune population are calculated.  The oxygen fugacities of sub-Neptunian mantle surfaces are predicted to exhibit considerable scatter primarily due to temperature variations.  Generally, the oxygen fugacity between the core-mantle boundary and the surface of the mantle varies by about 6 orders of magnitude for sub-Neptunes, which has major consequences for predicting the outgassing chemistry correctly.
\end{abstract}


\section{Introduction}
\label{sect:intro}

Stars are gaseous entities that may be described by a small number of key parameters.  One such parameter is the metallicity, which describes how enriched in ``metals" (elements heavier than hydrogen and helium in the language of astronomers) the stellar atmosphere is.  In exoplanets where the mass is dominated by rock (whether molten or solidified), a more natural parameter is the oxygen fugacity of the mantle (e.g., \citealt{th24,heng25}).

The oxygen fugacity is a relatively new concept in exoplanet science, having been adopted from the geoscience literature \citep{fm08}.  It is the generalization of the partial pressure of oxygen, if it existed in its gaseous form in a chemical reaction involving non-gaseous species \citep{f91}.  A fundamental chemical equilibrium is the iron-w\"{u}stite (IW) buffer,
\begin{equation}
2 \mbox{Fe} + \mbox{O}_2 \longleftrightarrow 2\mbox{FeO}.
\end{equation}
In the most naive description of a rocky body, its core\footnote{In the current study, we adopt the geoscience convention of ``core", whereas exoplanet scientists often refer to the combination of the iron core and silicate mantle as the ``core".} is made of pure iron (Fe) while its mantle is composed of ferrous iron (FeO).  The mantle may be in the liquid or solid state, depending on whether one is modeling sub-Neptunes with magma oceans or mature rocky planets, respectively. 


In this work, we are motivated by several reasons to carefully clarify the fundamental behavior of the oxygen fugacity in rocky bodies.

\begin{figure}[!ht]
\begin{center}
\vspace{0.1in} 
\includegraphics[width=\columnwidth]{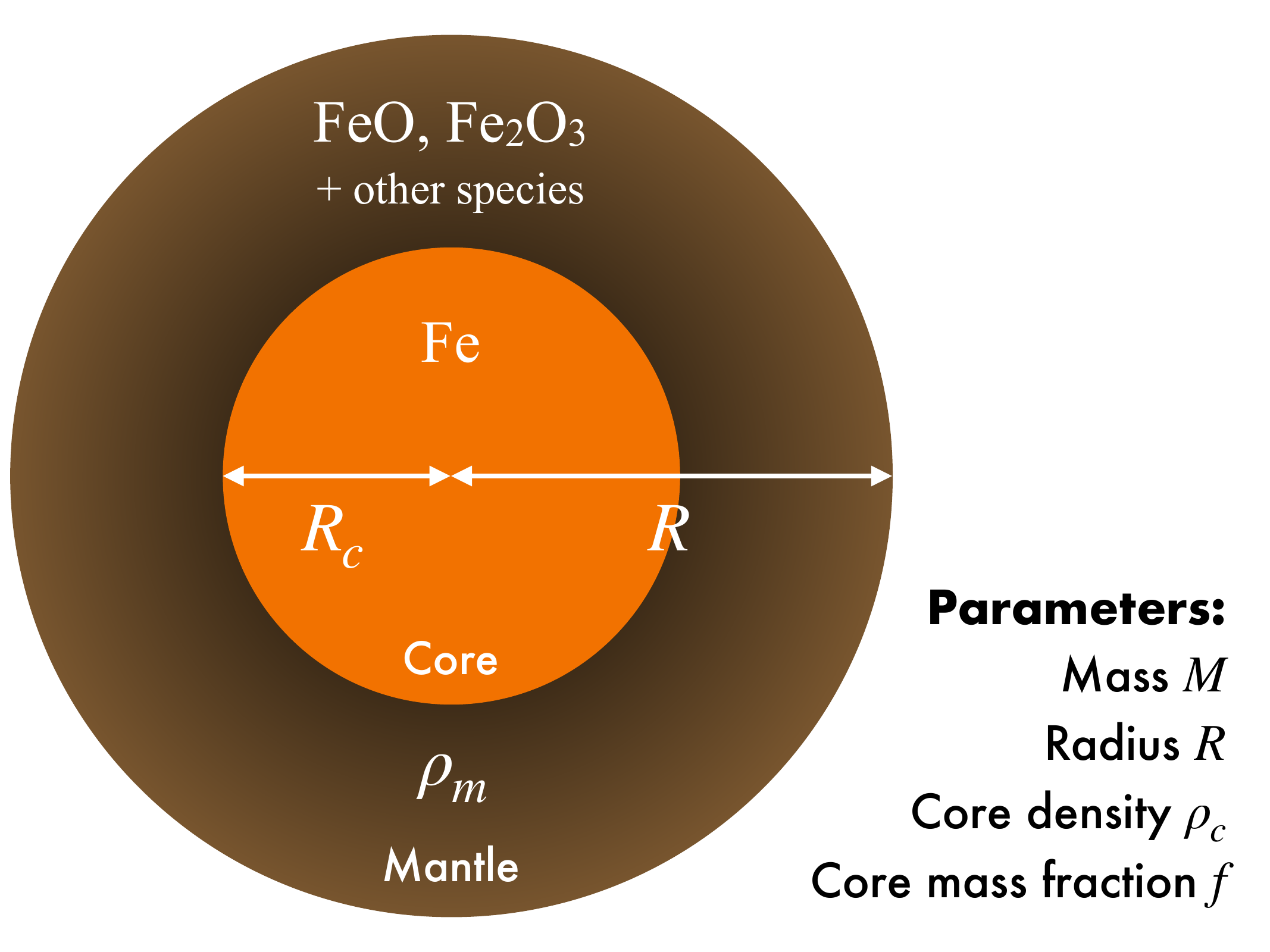}
\end{center}
\caption{Schematic of a rocky body considered in the current study.  The parameters are the mass of the rocky body $M$, its radius $R$, the mass density of the core $\rho_c$ and the core mass fraction $f$, as well as the temperature $T_s$ and pressure $P_s$ at the surface of the mantle.  The radius of the core $R_c$, the mass density of the mantle $\rho_m$ and the pressure at the core-mantle boundary $P_{\rm CMB}$ may be calculated using a structure model (see text).}
\label{fig:schematic}
\end{figure}

\subsection{Existence of an oxygen fugacity gradient in the mantle}

Consider a toy model of a rocky body (Figure \ref{fig:schematic}).  Even for a toy model, there is a second chemical reaction describing the interactions between iron and oxygen,
\begin{equation}
2 \mbox{FeO} + \frac{1}{2} \mbox{O}_2 \longleftrightarrow \mbox{Fe}_2\mbox{O}_3.
\end{equation}
Within the mantle, iron exists in the form of ferrous or ferric iron (Fe$_2$O$_3$). 

The relative partitioning between these two species depends on both temperature and pressure.  Since there must be temperature and pressure gradients from the surface of the core (known as the ``core-mantle boundary") to the surface of the mantle, it follows that an oxygen fugacity gradient must exist across the mantle\footnote{If the mantle is assumed to be well-mixed, such that the ratio of Fe$^{3+}$ to Fe$^{2+}$ is uniform throughout.}.  While a more realistic model of the mantle needs to include silicon and magnesium, our toy model of only iron and oxygen suffices to demonstrate this fundamental behavior.

This mantle $f_{\rm O_2}$ gradient is often overlooked or ignored in theoretical calculations \citep{kite20,sy22,young23,misener23,rogers24,seo24,cherubim25,werlen25}.  Calculating the oxygen fugacity at the surface of the mantle allows for the outgassing chemistry of secondary or hybrid atmospheres to be predicted (e.g., \citealt{th24}).  A central goal of the current study is to demonstrate that the oxygen fugacity gradient across the mantle generally varies by orders of magnitude and cannot be ignored.

\subsection{Calculating the oxygen fugacity (rather than parametrizing it)}

The formation history of the rocky body endows it with a bulk oxygen abundance (the mass of oxygen relative to its total mass) and a core mass fraction (the relative mass of the core to the total mass).  In past work, the oxygen fugacity at the surface of the mantle was either treated as a free parameter \citep{heng25} or estimated using a complex model that included planet formation and atmospheric escape \citep{cherubim25}.  Here, we construct a simple structure model that parametrizes the core mass fraction, which in turn allows us to compute the bulk oxygen abundance and oxygen fugacity.  The core mass fraction is left as a free parameter (among the trio), because planet formation theory is beyond the scope of the current study.


\subsection{Empirical relationship between mass of rocky body and its upper-mantle oxygen fugacity}

In the Solar System, there is an empirical relationship between the mass of a rocky body and the oxygen fugacity of its upper mantle.  Specifically, more massive bodies are inferred to have more oxidized upper mantles \citep{wadhwa08,cw19}.  \cite{deng20} have previously calculated the oxygen fugacity gradient across the mantles of Earth, Mars and the Moon.  In this work, we demonstrate that these oxygen fugacity gradients may be reproduced using a simple thermodynamic model.

We use a combination of a thermodynamic model and a simple structure model to elucidate the mechanism behind the increasing oxygen fugacity with planetary mass.  Furthermore, as the oxygen-fugacity-versus-mass relationship has only been studied up to the limit of Earth's mass, we wish to understand how it behaves at higher masses, especially since sub-Neptunes are believed to have core-plus-mantle masses that peak at around 4 Earth masses \citep{ro21}.

\subsection{Layout of paper}

Section \ref{sect:methods} is devoted to describing our methodology, which includes a structure model, a thermodynamic model and a prescription for the thermal profile of the mantle.  In Section \ref{sect:results}, we present our results for both Solar System bodies and sub-Neptunes.  In Section \ref{sect:discuss}, we perform a comparison to previous studies and describe opportunities for future work.

\section{Methodology}
\label{sect:methods}

\subsection{Structure model} \label{sect:structure}

To calculate the temperature and pressure structure of a rocky body, we construct a simple structure model (Figure \ref{fig:schematic}).  We consider a rocky body that may either be a planet (or exoplanet), a moon or the rocky component (core-plus-mantle) of a sub-Neptune.  It consists of a core of pure iron and a mantle.  The rocky body is parametrised by a mass $M$ and a radius $R$.  For rocky exoplanets with thin atmospheres (that make up a negligible radial extent of the planetary radius), both are measurable quantities (via the radial velocity and transit methods, respectively).  Thus, the mass density of the exoplanet $\rho$ is also measurable.  

For the hydrogen-dominated atmospheres of sub-Neptunes, the rocky component dominates the mass (about 99\%) but the planetary radius is $R_p \sim 2R$ \citep{owen19}.  Atmospheric escape calculations estimate $R \approx 0.8 R_p$ (\citealt{ro21}; see Appendix \ref{append:ro21}).

The third parameter of the structure model is the mass density of the core $\rho_c \sim 10$ g cm$^{-3}$, which we assume for simplicity to be constant.  The fourth parameter is the mass of the core relative to $M$, otherwise known as the ``core mass fraction" $f$.

The volumes of the core and mantle are $V_c = f M/\rho_c$ and $V_m = (1-f)M/\rho_m$, respectively.  It thus follows that the mass density of the rocky body is
\begin{equation}
\rho = \frac{M}{V_c + V_m} = \left( \frac{f}{\rho_c} + \frac{1-f}{\rho_m} \right)^{-1}.
\end{equation}
When $f=1/2$, $\rho$ is the harmonic mean of $\rho_c$ and $\rho_m$.  Since $\rho = 3M/4\pi R^3$, one may solve for the mass density of the mantle,
\begin{equation}
\rho_m = \frac{(1-f) \rho \rho_c}{\rho_c - f\rho}.
\end{equation}

The acceleration due to gravity is
\begin{equation}
\begin{split}
g &= \frac{{\cal G}}{r^2} \left[ \frac{4\pi}{3} \rho_c R_c^3 + \frac{4\pi}{3} \rho_m \left( r^3 - R_c^3 \right) \right] \\
&= \frac{4 \pi {\cal G}}{3} \left[ \frac{R_c^3}{r^2} \left( \rho_c - \rho_m \right) + \rho_m r \right],
\end{split}
\end{equation}
where ${\cal G}$ is the universal gravitational constant and $r$ is the radial coordinate.  The radius of the core is
\begin{equation}
R_c = \left( \frac{3 f M}{4 \pi \rho_c} \right)^{1/3}.
\end{equation}

Let $P_s$ and $P_{\rm CMB}$ be the pressures at the surface of the mantle (which is also the atmospheric surface pressure) and the core-mantle boundary, respectively.  By applying hydrostatic equilibrium,
\begin{equation}
\int^{P_s}_{P_{\rm CMB}} dP = - \rho_m \int^{R}_{R_c} g ~dr,
\end{equation}
one may solve for the pressure at the core-mantle boundary,
\begin{equation}
\begin{split}
P_{\rm CMB} =& P_s + \frac{4 \pi {\cal G} \rho_m}{3} \left[ \frac{\rho_m}{2} \left( R^2 - R^2_c \right) \right. \\
&\left.+ \left( \rho_c - \rho_m \right) R_c^2 \left( 1 - \frac{R_c}{R} \right) \right].
\end{split}
\end{equation}

\begin{figure}[!ht]
\begin{center}
\vspace{0.1in} 
\includegraphics[width=\columnwidth]{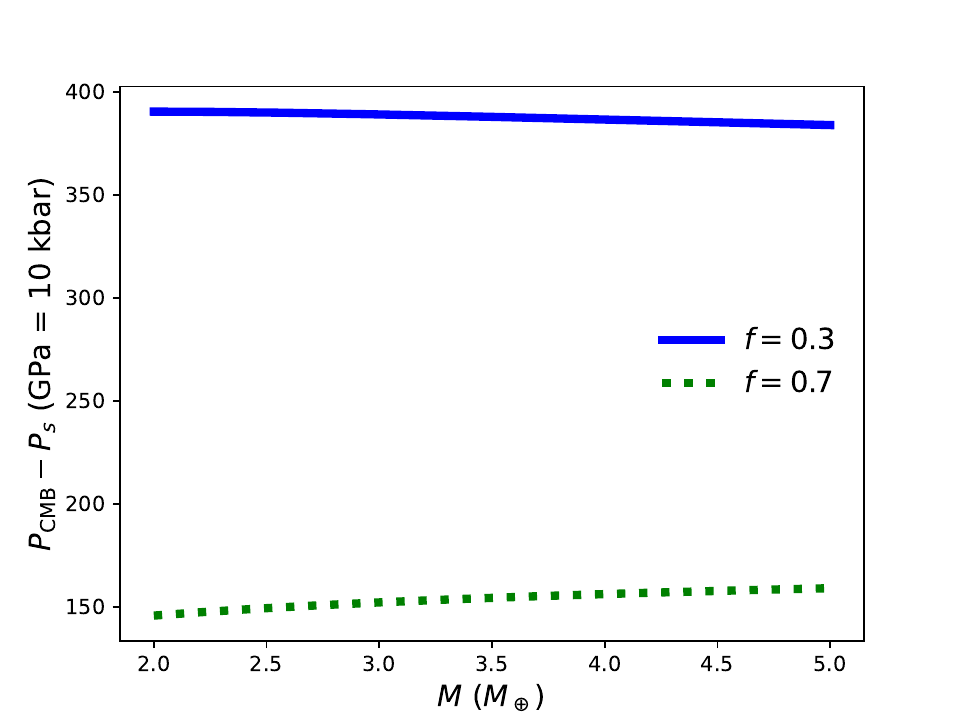}
\end{center}
\caption{Difference between the pressures at the core-mantle boundary and surface of the mantle, as a function of the mass of a sub-Neptune.  The mass-radius relation of \cite{ck17} is used as an illustration.  We assume $M \approx M_p$, $R=0.8R_p$ and $\rho_c = 10$ g cm$^{-3}$.}
\label{fig:structure}
\end{figure}

Focusing on sub-Neptunes, Figure \ref{fig:structure} shows calculations of $P_{\rm CMB} - P_s$ as a function of the planetary mass.  To relate the planetary radius to the mass, we use the empirical mass-radius relation of \cite{ck17},
\begin{equation}
R_p = 1.23 R_\oplus ~\left( \frac{M_p}{2.04 M_\oplus} \right)^{0.589},
\end{equation}
where $M_p$ is the planetary mass.  For illustration, we assume an Earth-like core mass fraction of $f=0.3$ \citep{ms95} as well as $f=0.7$.  Generally, $P_{\rm CMB} \sim 100$ GPa (1 Mbar) has a weak dependence on the planetary mass and a more pronounced dependence on the core mass fraction.  Lower values of $f$ correspond to more massive mantles and thus higher values of pressure at the core-mantle boundary.  The trend of decreasing $P_{\rm CMB} - P_s$ with $M$ is an artefact of using the \cite{ck17} relation (and $R=0.8R_p$), because it produces denser mantles than cores ($\rho_m > \rho_c$) for $f=0.3$.

\begin{figure*}[!ht]
\begin{center}
\includegraphics[width=\columnwidth]{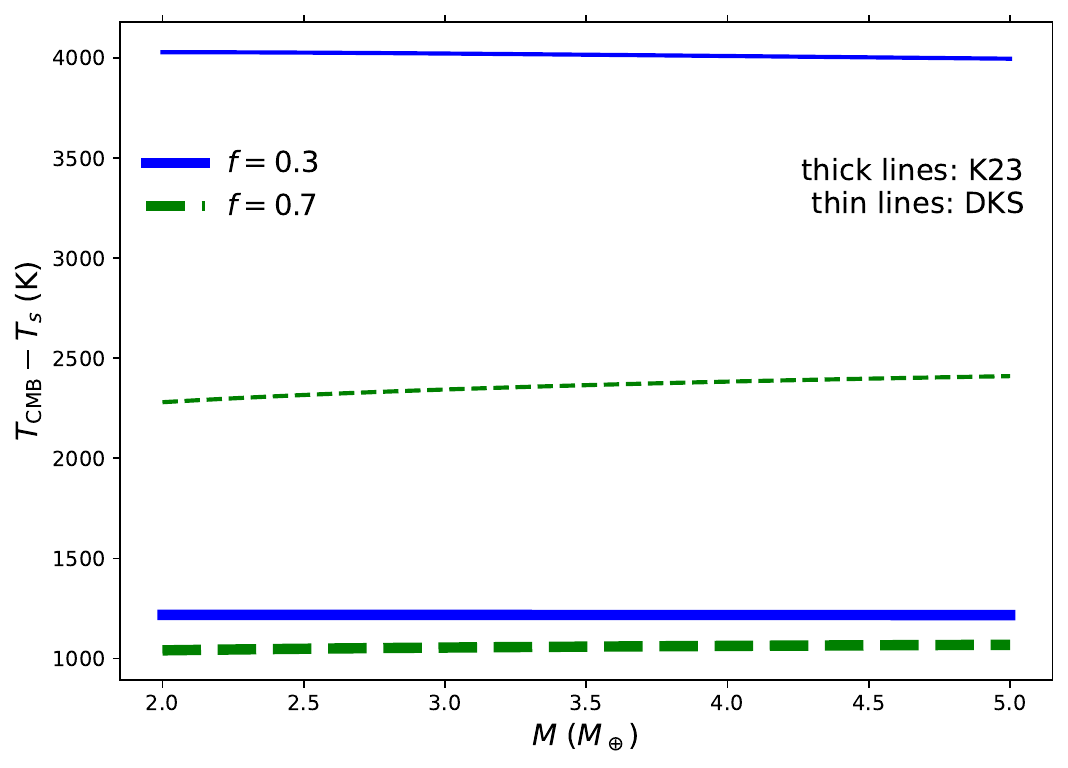}
\includegraphics[width=\columnwidth]{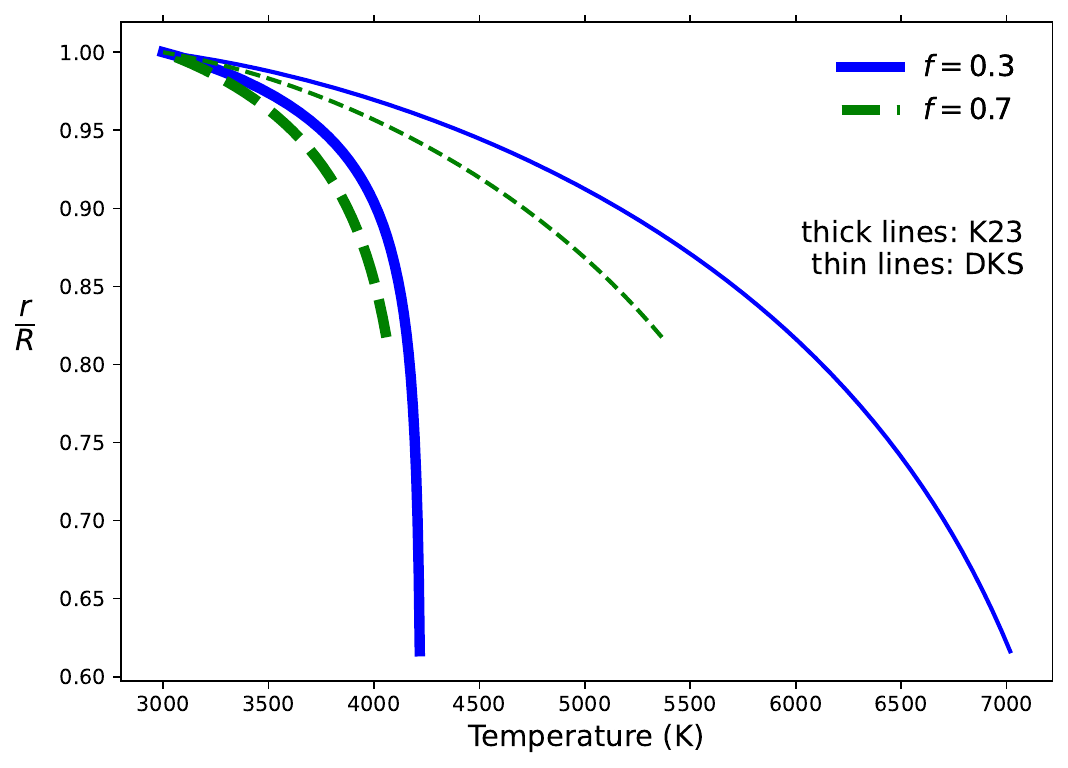}
\end{center}
\caption{Left panel: difference in temperature between the core-mantle boundary and the surface of the mantle for two different core mass fractions ($f=0.3$ and $0.7$).  The mass-radius relation of \cite{ck17} is used as an illustration.  Right panel: examples of mantle temperature-pressure profiles for $M=3.5 ~M_\oplus$.  In both panels, ``K23" and ``DKS" refer to the formulations of \cite{korenaga23} (thick curves) and \cite{de13} (thin curves), respectively.  For illustration, we assume $T_s = 3000$ K, $P_s = 1$ GPa, $M \approx M_p$, $R=0.8R_p$ and $\rho_c = 10$ g cm$^{-3}$.} 
\label{fig:temperatures}
\end{figure*}

The empirical mass-radius relation is only used in Figures \ref{fig:structure} and \ref{fig:temperatures} to explore model trends.  Later, we will remove this assumption by using the properties of the synthetic sub-Neptune population generated by \cite{ro21}.

\subsection{Oxygen budget}

Consider only iron and oxygen.  Let the number of atoms/molecules of the $i$-th species be $N_i$.  The core mass fraction is
\begin{equation}
f = \frac{56 N_{\rm Fe}}{56 N_{\rm Fe} + 72 N_{\rm FeO} + 80 N_{\rm FeO_{1.5}}},
\end{equation}
where we have written the stoichiometry of ferric iron as FeO$_{1.5}$.  By defining
\begin{equation}
x \equiv \frac{N_{\rm FeO_{1.5}}}{N_{\rm FeO}},
\end{equation}
one obtains
\begin{equation}
N_{\rm Fe} = N_{\rm FeO} ~\frac{f(9+10x)}{7(1-f)}.
\label{eq:NFe}
\end{equation}

The bulk oxygen abundance, by mass, is
\begin{equation}
z = \frac{16 N_{\rm FeO} + 24 N_{\rm FeO_{1.5}}}{16 N_{\rm FeO} + 24 N_{\rm FeO_{1.5}} + 56 \left( N_{\rm Fe} + N_{\rm FeO} + N_{\rm FeO_{1.5}}\right)}.
\end{equation}
By using equation (\ref{eq:NFe}) to eliminate $N_{\rm Fe}$ from the preceding equation, we obtain
\begin{equation}
z = \frac{(2+3x)(1-f)}{9+10x}.
\label{eq:oxygen_abundance}
\end{equation}

The ratio $x$ appears in the thermodynamic expression used to calculate the oxygen fugacity.  Therefore, it is more useful to express $x$ in terms of the other quantities,
\begin{equation}
x = \frac{9z - 2(1-f)}{3(1-f) - 10z}.
\end{equation}
Since both the numerator and denominator of $x$ need to be positive, this places lower and upper bounds on the bulk oxygen abundance,
\begin{equation}
\frac{2(1-f)}{9} \le z \le \frac{3(1-f)}{10}.
\end{equation}
Given a chosen value of the core mass fraction, the bulk oxygen abundance can exist only within a narrow range of values.  For example, when $f=0.5$ then $0.11 \le z \le 0.15$.  Since the lower and upper bounds are similar, a good approximation is $z \approx 0.26 (1-f)$.

The relationship between $f$, $z$ and $x$ generalizes when magnesium and silicon are included, since one has to account for the formation of additional species (e.g., MgO, SiO$_2$, olivine) in the mantle.

\subsection{Temperature-pressure profile in the mantle}
\label{subsect:tp_profiles}

\begin{figure*}[!ht]
\begin{center}
\includegraphics[width=\columnwidth]{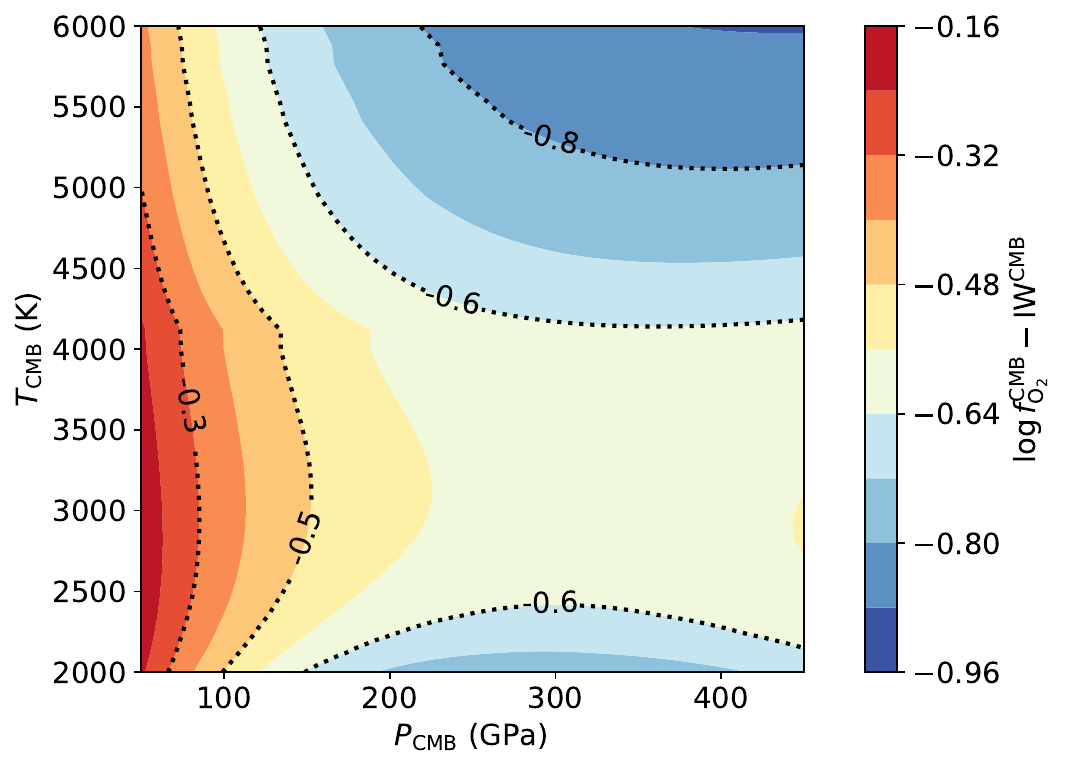}
\includegraphics[width=\columnwidth]{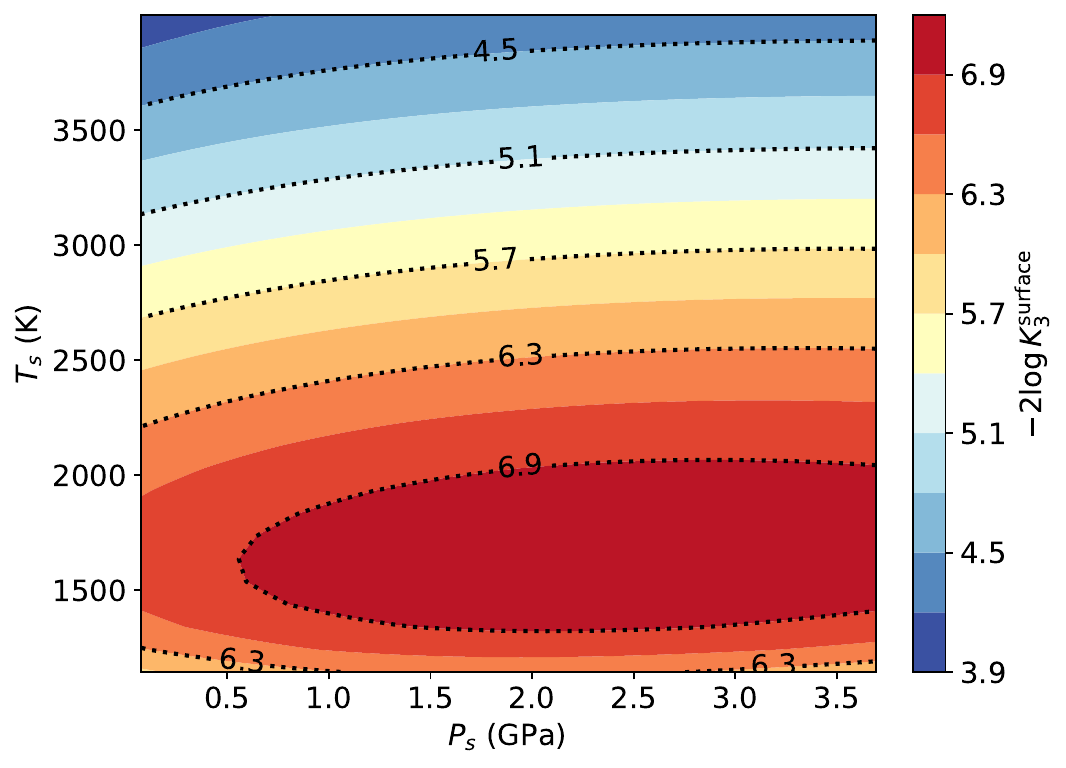}
\end{center}
\caption{Left panel: variation of the oxygen fugacity at the core-mantle boundary across temperature and pressure.  Right panel: variation of the component of the oxygen fugacity, at the surface of the mantle, that does not depend on $x$ (see text for detailed explanation).}
\label{fig:fugacity_behavior}
\end{figure*}

To compute the gradient of oxygen fugacity across the mantle, one requires a temperature-pressure profile.  An adiabatic temperature profile is assumed to connect the atmospheric surface temperature $T_s$ and the temperature at the core-mantle boundary $T_{\rm CMB}$.  The exact shape of the adiabatic temperature gradient depends on mantle composition.  Without calculating our own temperature-pressure profile, the closest match to our mantle of only iron and oxygen is the formulation of \cite{korenaga23}, who assumed a composition of the pyrolitic bulk silicate Earth: $42.2\%$ MgO, $8.7\%$ FeO and $49.1\%$ SiO$_2$ (by weight percentage, i.e., percentage by mass).  It is based on the thermodynamic database of \cite{mk19,mk19b} for high-pressure magmatic liquids, which is calibrated up to the Earth's core-mantle boundary pressure of about 140 GPa.

The adiabatic temperature gradient is \citep{korenaga23}
\begin{equation}
\frac{dT}{dP} = \frac{\alpha T}{\rho_{\rm melt} C_{\rm P}},
\end{equation}
where $T$ is the temperature, $P$ is the pressure, $\alpha$ is the thermal expansion coefficient, $\rho_{\rm melt}$ is the magma ocean density and $C_{\rm P}$ is the specific heat capacity, at constant pressure, of the magma-ocean mantle.  Equations (6), (7) and (8) of \cite{korenaga23} provide fitting functions for these quantities:
\begin{equation}
\begin{split}
\alpha =& 3.622 \times 10^{-5} \mbox{ K}^{-1} ~\exp \left[ -2.377 \times 10^{-5} \right. \\
& \left. \times \left( \frac{T}{1 \mbox{ K}} \right) - 0.0106 \left(\frac{P}{1 \mbox{ GPa}}\right) \right], \\
\frac{\rho_{\rm melt}}{1 \mbox{ kg m}^{-3}} =& 2870 - 0.082 \left( \frac{T}{1 \mbox{ K}} \right) + 162 \left(\frac{P}{1 \mbox{ GPa}}\right)^{0.58},\\
\frac{C_{\rm P}}{1 \mbox{ J kg}^{-1} \mbox{ K}^{-1}} =& 627 + 0.411\left( \frac{T}{1 \mbox{ K}} \right) - 0.211\left(\frac{P}{1 \mbox{ GPa}}\right).
\end{split}
\label{eq:korenaga23}
\end{equation}

An alternative formulation of the adiabatic temperature gradient is given by \cite{stixrude09} and \cite{de13}, who excluded iron and considered the MgO-SiO$_2$ system\footnote{The two studies actually considered MgO, SiO$_2$, MgSiO$_3$ and Mg$_2$SiO$_4$ in the chemical space spanned by MgO and SiO$_2$.}.  The fitting functions for the Helmholtz free energies of magmatic liquids are based on first-principles molecular dynamics simulations \citep{dekoker09,de13}, which allows the entropy and thus adiabat to be constructed.  The range of validity of this formulation in terms of pressure and temperature is unclear, but their results are comparable to experimental data up to the pressure associated with Earth's core-mantle boundary \citep{dekoker09}.  \cite{de13} provides newer fitting functions than \cite{dekoker09}, which are used in the \texttt{BurnMan} software package  \citep{myhill23}. 


As neither formulation of the adiabatic temperature profile was designed for the core-mantle pressures of sub-Neptunes, they inevitably involve extrapolation to higher pressures.  Figure \ref{fig:temperatures} provides visual examples that the parametrization of \cite{korenaga23} is more conservative compared to that of \cite{de13}, where the latter tends to produce steep temperature gradients.  It is beyond the scope of the present study to examine if such steep temperature gradients will hold for iron-bearing silicate melts.  Qualitatively, the inclusion of ferrous iron potentially decreases the melting temperature of silicate melts and produces cooler adiabats.  Thus, we choose to use the parametrization
 of \cite{korenaga23} when modeling the thermal structures of sub-Neptunes.  For Earth, we will see that the choice of temperature-pressure profile produces a difference in the oxygen fugacity, at the surface of the mantle, of about an order of magnitude.

\subsection{Thermodynamics}

The reaction involving ferrous iron may be rewritten as
\begin{equation}
\mbox{Fe} + \frac{1}{2} \mbox{O}_2 \longleftrightarrow \mbox{FeO},
\label{eq:reaction1}
\end{equation}
while the reaction involving ferric iron may be rewritten as
\begin{equation}
\mbox{FeO} + \frac{1}{4} \mbox{O}_2 \longleftrightarrow \mbox{FeO}_{1.5}.
\label{eq:reaction2}
\end{equation}
These two reactions may be combined to yield
\begin{equation}
3 \mbox{FeO} \longleftrightarrow 2\mbox{FeO}_{1.5} + \mbox{Fe}.
\label{eq:reaction3}
\end{equation}
A key explanation for the model trends we will elucidate later is that increasing pressure at the core-mantle boundary will favor the forward reaction in the preceding expression \citep{ww05,fm08,armstrong19,kuwahara23,zhang24}. 

\subsubsection{Calculating IW}

For the IW buffer in equation (\ref{eq:reaction1}), the equilibrium constant is
\begin{equation}
K_1 = \frac{a_{\rm FeO}}{a_{\rm Fe} f_{\rm O_2}^{1/2}} = \frac{1}{f_{\rm O_2}^{1/2}},
\end{equation}
where $a_{\rm Fe}=1$ and $a_{\rm FeO}=1$ because the reference buffer consists of pure Fe and FeO.  Setting these activities to unity is the very definition of the IW buffer.  In the preceding equation, it is understood that the oxygen fugacity $f_{\rm O_2}$ is given in units of the reference pressure $P_0=1$ bar.  Written in logarithmic units of base 10, the oxygen fugacity associated with the IW buffer is
\begin{equation}
\mbox{IW} = \frac{2}{{\cal R}T ~\ln{10}} \left( G_{\rm FeO} - G_{\rm Fe} - \frac{1}{2} G_{\rm O_2} \right).
\label{eq:IW}
\end{equation}

We use the IW buffer comprising liquid Fe and FeO \citep{hirschmann22} throughout this study, except for the Solar System benchmarks in Section \ref{sec:benchmark} where the IW buffer comprising solid Fe and FeO is used \citep{campbell09}. Appendix \ref{sec:IW} details how the liquid IW buffer is calculated based on \cite{komabayashi14}, and Supplementary Table S4 in \cite{campbell09} provides a fitting function for the solid IW buffer.

\subsubsection{Calculating $x$ and $z$ given $f$}

Let the activity of the $i$-th species be $a_i$.  The equilibrium constant for the reaction in (\ref{eq:reaction3}) is
\begin{equation}
K_3 = \frac{a_{\rm Fe} a_{\rm FeO_{1.5}}^2}{a_{\rm FeO}^3} = \frac{X_{\rm FeO_{1.5}}^2}{X_{\rm FeO}^3},
\end{equation}
where $X_i = N_i/N$ is the relative abundance by number of the $i$-th species and $N$ is the total number of particles in the mantle.  The second equality comes from recognizing that $a_{\rm Fe}=1$ (as the core is assumed to consist of pure iron) and assuming that the activity coefficients are unity.

By recognising that $X_{\rm FeO_{1.5}} + X_{\rm FeO}=1$, one may derive $X_{\rm FeO}=1/(1+x)$ and $X_{\rm FeO_{1,5}}=x/(1+x)$.  It follows that
\begin{equation}
K_3 = x^2 (1+x).
\label{eq:K3_1}
\end{equation}

The equilibrium constant is related to the Gibbs free energies via
\begin{equation}
- {\cal R} T ~\ln{K_3} = G_{\rm Fe} + 2 G_{\rm FeO_{1.5}} - 3 G_{\rm FeO},
\label{eq:K3_2}
\end{equation}
where ${\cal R}$ is the ideal gas constant and $G_i$ is the Gibbs free energy associated with the $i$-th species.  Since the chemical equilibration between Fe, FeO and FeO$_{1.5}$ occurs at the core-mantle boundary, the Gibbs free energies are evaluated at $T=T_{\rm CMB}$ and $P=P_{\rm CMB}$.

By combining equations (\ref{eq:K3_1}) and (\ref{eq:K3_2}), one may solve numerically for $x$ given $T_{\rm CMB}$ and $P_{\rm CMB}$.  By substituting the value of $x$ into equation (\ref{eq:oxygen_abundance}), one may solve for $z$ given $f$.

\subsubsection{Calculating the oxygen fugacity}

For the reaction involving ferric oxide in (\ref{eq:reaction2}), the equilibrium constant is
\begin{equation}
K_2 = \frac{a_{\rm FeO_{1.5}}}{a_{\rm FeO} f_{\rm O_2}^{1/4}} = \frac{x}{f_{\rm O_2}^{1/4}},
\end{equation}
where the second equality assumes the activity coefficients to again be unity.  It follows that
\begin{equation}
\begin{split}
\log{f_{\rm O_2}} =& \frac{4}{{\cal R}T ~\ln{10}} \left( G_{\rm FeO_{1.5}} - G_{\rm FeO}  \right. \\
&\left. - \frac{1}{4} G_{\rm O_2} + {\cal R} T \ln{x} \right).
\end{split}
\label{eq:fO2_toy}
\end{equation}
The preceding equation describes the oxygen fugacity across the mantle.  It depends on both thermodynamics (via the Gibbs free energies) and the oxygen abundance (via $x$).  Under thermodynamic equilibrium, this $f_{\rm O_2}$ has to be equal to the $f_{\rm O_2}$ determined by reaction \eqref{eq:reaction1} that occurs at the core-mantle boundary.

\subsubsection{Evaluating the Gibbs free energies and volume integral}

Appendix \ref{append:gibbs} provides details on how the individual Gibbs free energies are computed.  It includes our curation of various fitting functions from existing thermodynamic databases.

When computing the Gibbs free energies, one needs to evaluate an integral of the molar volume $V(P)$ over pressure.  The limits of integration are from a reference pressure $P_0$ to an arbitrary pressure $P$.  Typically, the function $P(V)$ is explicitly given, but the expression for $V(P)$ is implicit.  To perform the integration involves numerically solving for $V(P)$, which is computationally costly.  Instead, we develop a fast, semi-analytical method that requires only two numerical solves for $V(P_0)$ and $V(P)$, while the rest of the volume integral is evaluated analytically.  Appendix \ref{append:volume_integral} reports this technical innovation with the key equation being (\ref{eq:integrand-P}).  Such an innovation is critical for sampling parameter space efficiently.

While we have considered chemical reactions involving only iron and oxygen, the Gibbs free energies involve equations of state that have been calibrated for more complex melt compositions, e.g., Table \ref{tab:eos-BM4} lists equation-of-state parameter values for melts involving iron, silicon, magnesium and oxygen \citep{deng20,hirschmann22}.  Furthermore, these melt compositions are used for deriving the equations of state and are not consistent with the ones assumed for the temperature-pressure profiles.

\subsubsection{Relating the oxygen fugacity at the core-mantle boundary versus the mantle surface}
\label{subsect:fO2_behavior}

We now denote the oxygen-fugacity at the core-mantle boundary and mantle surface by $f^{\rm CMB}_{\rm O_2}$ and $f^{\rm surface}_{\rm O_2}$, respectively.  Otherwise, $f_{\rm O_2}$ generally refers to the oxygen fugacity within the mantle.  Combining equations (\ref{eq:IW}), (\ref{eq:K3_2}) and (\ref{eq:fO2_toy}) yields
\begin{equation}
\log f_{\rm O_2} - \mbox{IW} = -2\log K_3 + 4\log x.
\label{eq:K3_x}
\end{equation}
The preceding equation is simply a convenient way of collecting all of the relevant Gibbs free energies into the function $K_3$.

Metallic iron, ferrous iron and ferric iron are only in equilibrium at the core-mantle boundary.  This permits the use of the equilibrium constant in equation (\ref{eq:K3_1}), which we substitute into equation (\ref{eq:K3_x}) to obtain
\begin{equation}
\log f_{\rm O_2}^{\rm CMB} - \mbox{IW}^{\rm CMB} = -2\log (1+x),
\label{eq:fo2_cmb}
\end{equation}
where $x$ is evaluated at $T=T_{\rm CMB}$ and $P=P_{\rm CMB}$.  The preceding equation predicts that any scatter in the value of $f_{\rm O_2}^{\rm CMB}$ is due to variations in the value of $x$.  This in turn stems from variations in the values of $T_{\rm CMB}$ and $P_{\rm CMB}$, which ultimately originate from variations in $T_s$ and $P_s$.  It also predicts that as the relative abundance of ferric iron increases, $x$ increases and $\log f_{\rm O_2}^{\rm CMB} - \mbox{IW}^{\rm CMB}$ decreases.

A key assumption we make is that magma ocean convection transports and preserves the value of $x$ from the core-mantle boundary to the surface of the mantle, such that we may write
\begin{equation}
\log f_{\rm O_2}^{\rm surface} - \mbox{IW}^{\rm surface} = -2\log K_3^{\rm surface} + 4\log x,
\label{eq:fo2_surface}
\end{equation}
where $K_3^{\rm surface} \equiv K_3(T_s,P_s)$.  Variations in the values of $T_s$ and $P_s$ cause an additional scatter in $K_3^{\rm surface}$ and thus $f_{\rm O_2}^{\rm surface}$.  As the relative abundance of ferric iron increases, $x$ increases and $\log f_{\rm O_2}^{\rm surface} - \mbox{IW}^{\rm surface}$ increases.


Figure \ref{fig:fugacity_behavior} shows the basic behavior of $\log f_{\rm O_2}^{\rm CMB} - \mbox{IW}^{\rm CMB}$ across temperature and pressure at the core-mantle boundary.  As expected, the surface conditions exert a stronger influence on $\log f_{\rm O_2}^{\rm surface} - \mbox{IW}^{\rm surface}$ than those at the core-mantle boundary.

\subsection{Reproducibility}

\begin{figure*}[!ht]
\begin{center}
\includegraphics[width=0.95\columnwidth]{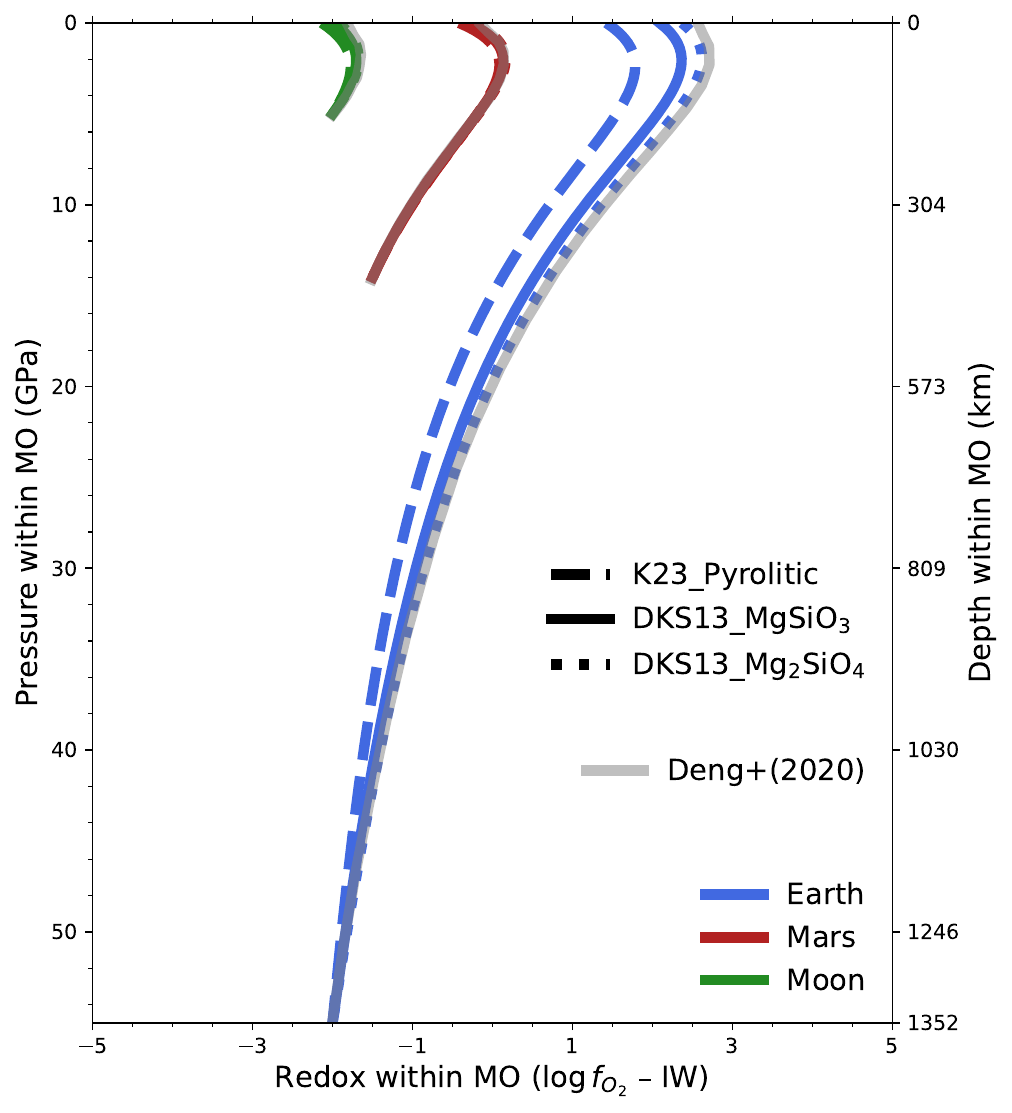}
\includegraphics[width=0.91\columnwidth]{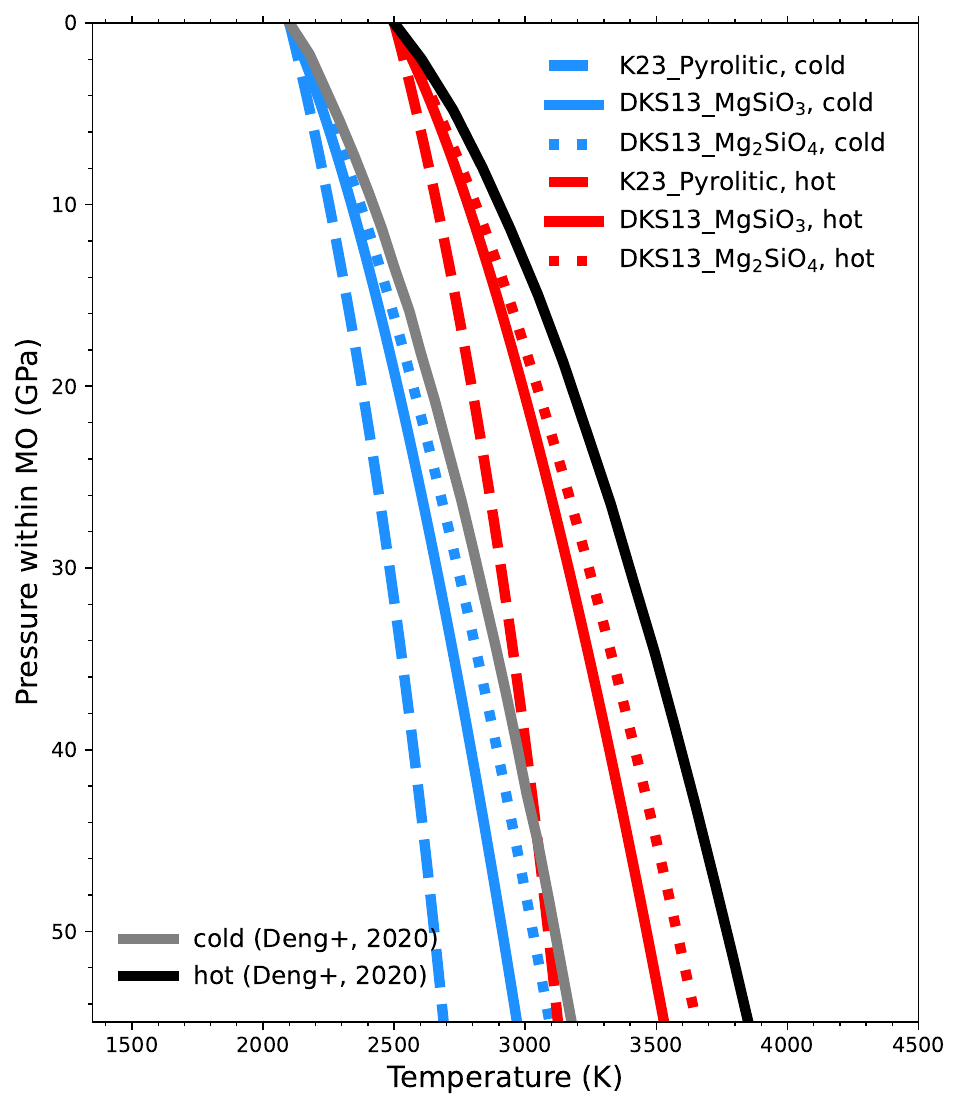}
\end{center}
\vspace{-0.1in}
\caption{Left panel: oxygen fugacity profiles calculated based on assuming various cold thermal profiles. Right panel: adiabatic temperature-pressure or thermal profiles corresponding to different assumed compositions (see text for details). The ``cold" vs. ``hot" profiles correspond to assumed surface temperatures of $T_s = 2100$ vs. 2500 K, respectively.  In both panels, DKS13 and K23 refer to the formulations of \cite{de13} and \cite{korenaga23}, respectively.  Curves from \cite{deng20} are reproduced for comparison.  ``MO'' refers to ``magma ocean".}
\label{fig:benchmark}
\end{figure*}

The generative artificial intelligence Claude Code (model: \texttt{Opus 5.5}) was used to perform an extensive check on scientific reproducibility.  It was given a detailed set of instructions for checking all of the equations in the manuscript, asked to verify if notation was degenerate and to independently reproduce Figures \ref{fig:structure} to \ref{fig:sub-Neptunes}.  It was provided with a data file that contained all of the properties of the curated synthetic sub-Neptune population.  It recalculated and verified the output used in Figure \ref{fig:sub-Neptunes}.  After independently reproducing the aforementioned figures, it was asked to perform an audit of the computer code used for the current study.  Several bugs were discovered and fixed.

Finally, it was asked to examine the model trends in Figure \ref{fig:sub-Neptunes} and perform an initial literature search for the studies listed in Section \ref{subsect:comparison}.  All of the suggestions generated by Claude Code were manually verified.

\section{Results}
\label{sect:results}

\subsection{Solar System benchmarks}
\label{sec:benchmark}

\cite{deng20} previously calculated mantle profiles of the oxygen fugacity for Earth, Mars and the Moon (see their Figure 2 and Supplementary Figure 7).  Our goal is to match these $f_{\rm O_2}$ profiles with our thermodynamic model alone (without using the structure model).  

Instead of using our structure model, we assume basal pressures of $P_{\rm CMB} = 55$, 14 and 5 GPa for Earth, Mars and the Moon, respectively, following \cite{deng20}.  The corresponding oxygen fugacities are $f^{\rm CMB}_{\rm O_2} = \mbox{IW}-2$, $\mbox{IW}-1.5$ and $\mbox{IW}-2$, respectively \citep{deng20}.  Given $P_{\rm CMB}$, $T_{\rm CMB}$ is computed using an adiabatic temperature-pressure profile by using $(T_s,P_s)$ as an anchor point.  The values of $T_{\rm CMB}$ and $P_{\rm CMB}$ are used to evaluate the Gibbs free energies of equation (\ref{eq:fO2_toy}).  Together with the value of $f^{\rm CMB}_{\rm O_2}$, equation (\ref{eq:fO2_toy}) may be used to solve for $x \equiv X_{\rm FeO_{1.5}}/X_{\rm FeO}$ for all three rocky bodies.  The same temperature-pressure profile is used for all three bodies, albeit extending to different basal pressures.

For the Solar System benchmarks, an additional term representing non-ideal mixing is added to equation \eqref{eq:fO2_toy}, which complicates the solution for $x$.  Details of how this is implemented is described in Appendix \ref{append:benchmark}.  Note that the assumed iron content of the silicate melt for Mars vs. Earth and the Moon are different:  25\% vs. 12.5\% (by number), respectively.

Given an adiabatic temperature-pressure profile and $x$, we calculate the profile of $\log f_{\rm O_2} - {\rm IW}$ across the mantle and along the adiabat using equations \eqref{eq:fO2_toy} and \eqref{eq:gamma_ratio}.  A key difference from the rest of the study is that we had to switch from using the liquid IW buffer of \cite{komabayashi14} to the solid-phase IW buffer of \cite{campbell09}. The fitting function from \cite{campbell09} is valid for pressures up to 100 GPa and temperatures in the range from 1000 to 2600 K, implying that some extrapolation involving the temperatures is performed.  For reproducing these Solar System benchmarks, we deliberately use the equation-of-state data from \cite{deng20}, which has since been superseded by \cite{zhang24}, in order to facilitate a direct comparison.  For the rest of the paper, we use data from the latter study.



The biggest uncertainty involved in reproducing these Solar System benchmarks is the specification of the temperature-pressure profiles, as we are unable to exactly reproduce the profiles used in \cite{deng20}.  Section \ref{subsect:tp_profiles} describes our procedure for computing adiabatic temperature-pressure or thermal profiles, which are based on either \cite{de13} or \cite{korenaga23}.  According to \cite{deng20}, their thermal profiles are based on \cite{dekoker09} and \cite{lf12}.


Supplementary Figure 3 of \cite{deng20} shows two thermal profiles: ``cold" vs. ``hot", which assume $T_s=2100$ vs. 2500 K, respectively; both are based on MgSiO$_3$ melts.  As \cite{deng20} do not explicitly state their assumption for the surface pressure, we assume $P_s=1$ bar.  In Figure \ref{fig:benchmark}, we attempt to reproduce the cold MgSiO$_3$ profile using the software package \texttt{BurnMan} \citep{myhill23}, which implements the \citet{de13} equation of state.  Our cold MgSiO$_3$ profile is about 200 K colder than that of \cite{deng20} across a broad range of pressures.  However, our cold magnesium-rich Mg$_2$SiO$_4$ profile almost matches the cold MgSiO$_3$ profile of \cite{deng20}; it is unclear if this is a coincidence.  The hot thermal profiles, which are not used for computing the $f_{\rm O_2}$ profiles, are even more discrepant compared to the hot MgSiO$_3$ profile of \cite{deng20}.

For Earth, the differences between the two cold thermal profiles (MgSiO$_3$ vs. Mg$_2$SiO$_4$) results in a surface oxygen fugacity that differs by about half an order of magnitude (Figure \ref{fig:benchmark}).  The computed oxygen fugacity profiles of Mars and the Moon are insensitive to the choice of adiabatic thermal profile.  When the thermal profile of \cite{deng20} is digitized and used to calculate the oxygen fugacity profiles, the agreement is essentially exact (Appendix \ref{append:benchmark} and Figure \ref{fig:additional_check_benchmarks}).

In summary, we are able to reproduce the Solar System benchmarks from \cite{deng20} using a simple and reproducible thermodynamic model.

\subsection{Synthetic sub-Neptune population}

\begin{figure*}[!ht]
\begin{center}
\includegraphics[width=0.65\columnwidth]{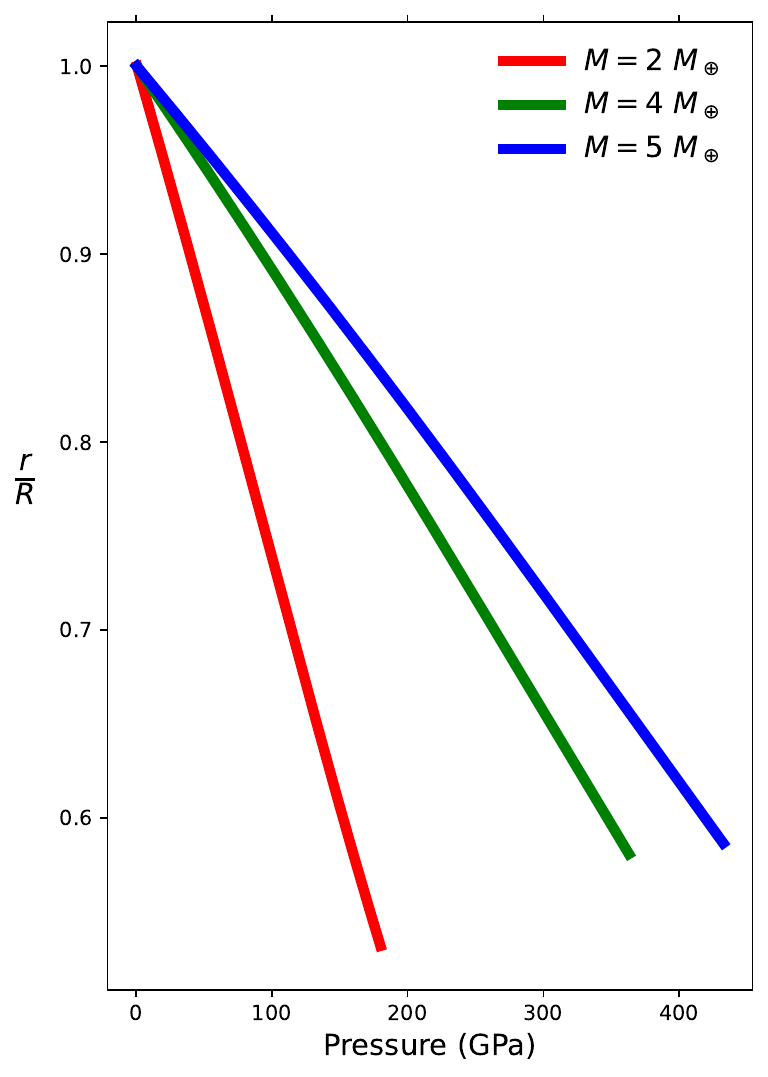}
\includegraphics[width=0.65\columnwidth]{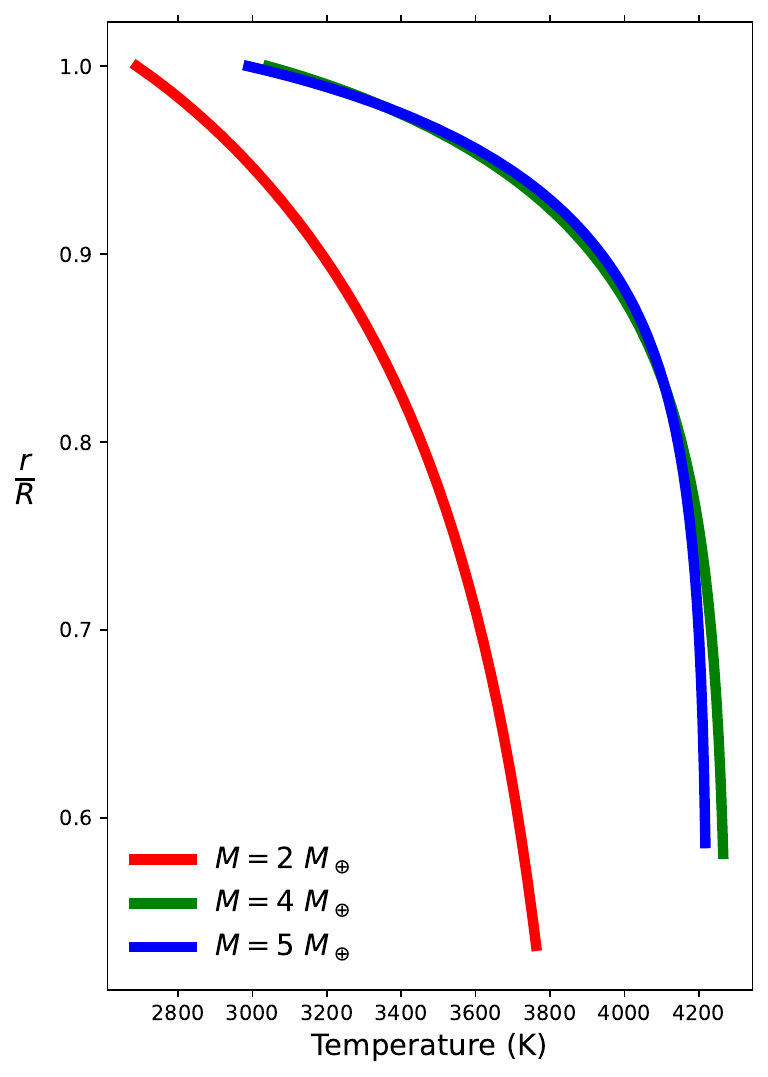}
\includegraphics[width=0.65\columnwidth]{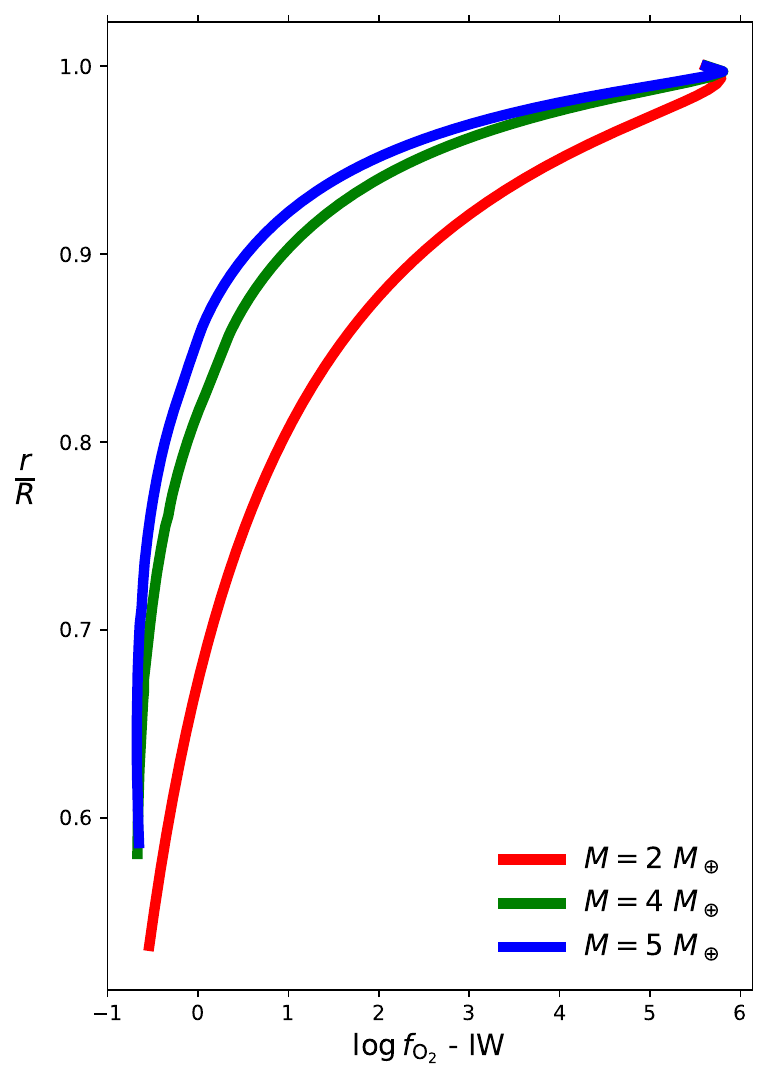}
\end{center}
\caption{Examples of pressure (left panel), temperature (middle panel) and oxygen fugacity (right panel) profiles from the synthetic sub-Neptune population.  For $M=2M_\oplus$, we have 1.3$R_\oplus$, $T_s=2689$ K and $P_s=0.8$ GPa.  For $M=4M_\oplus$, we have $1.5 R_\oplus$, $T_s=3042$ K and $P_s=0.7$ GPa.  For $M=5M_\oplus$, we have $1.6 R_\oplus$, $T_s=2989$ K and $P_s=0.6$ GPa.  A core mass fraction of $f=0.3$ is assumed.} 
\label{fig:tp_profiles}
\end{figure*}

\begin{figure*}[!ht]
\begin{center}
\includegraphics[width=\columnwidth]{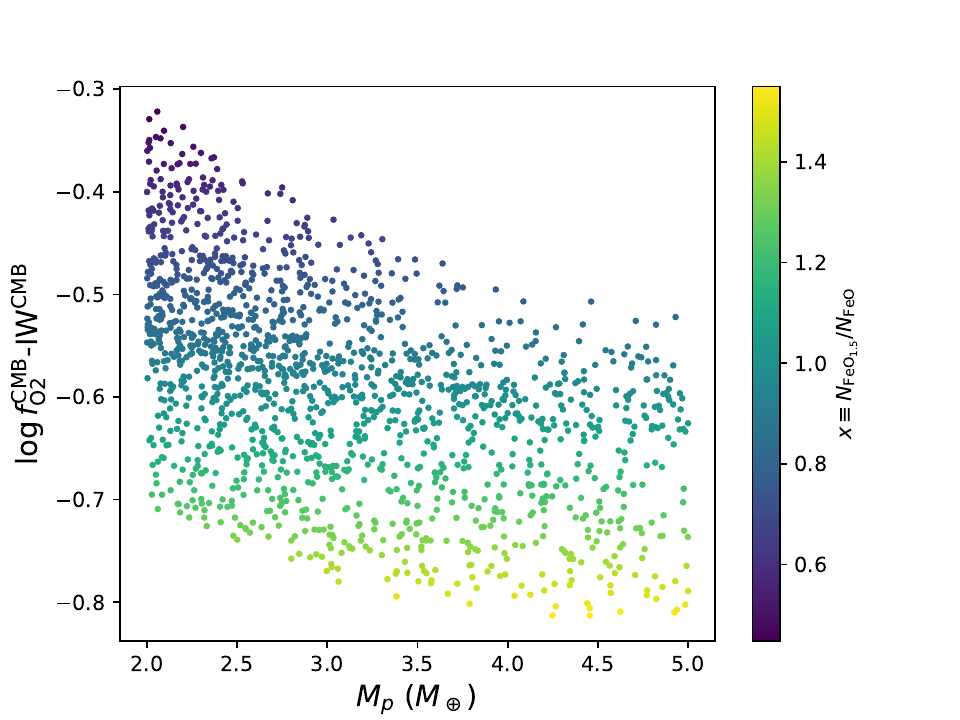}
\includegraphics[width=\columnwidth]{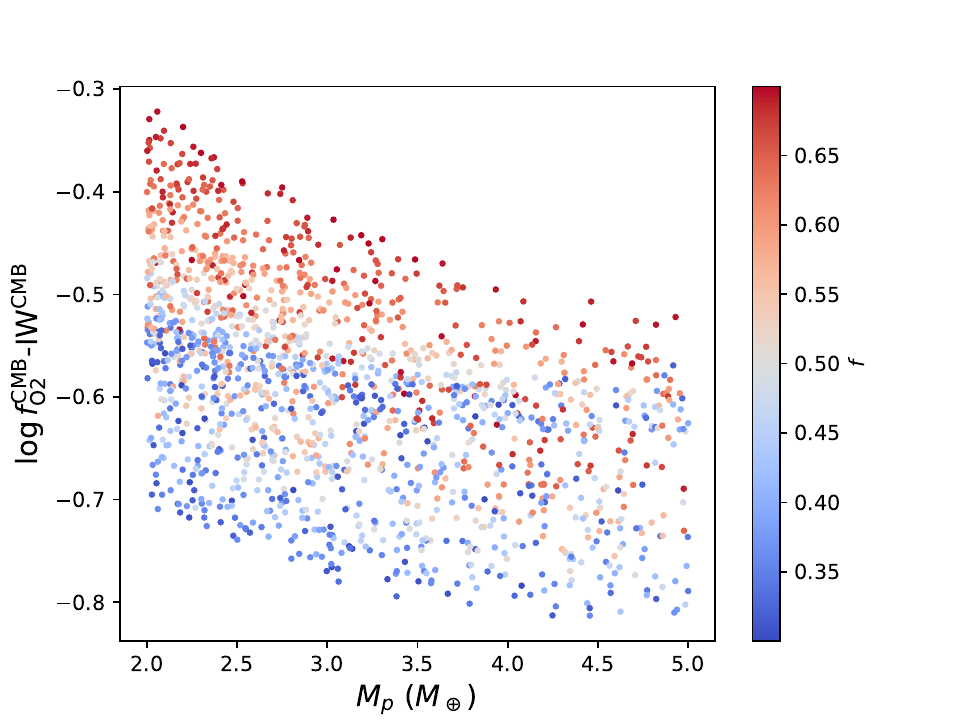}
\includegraphics[width=\columnwidth]{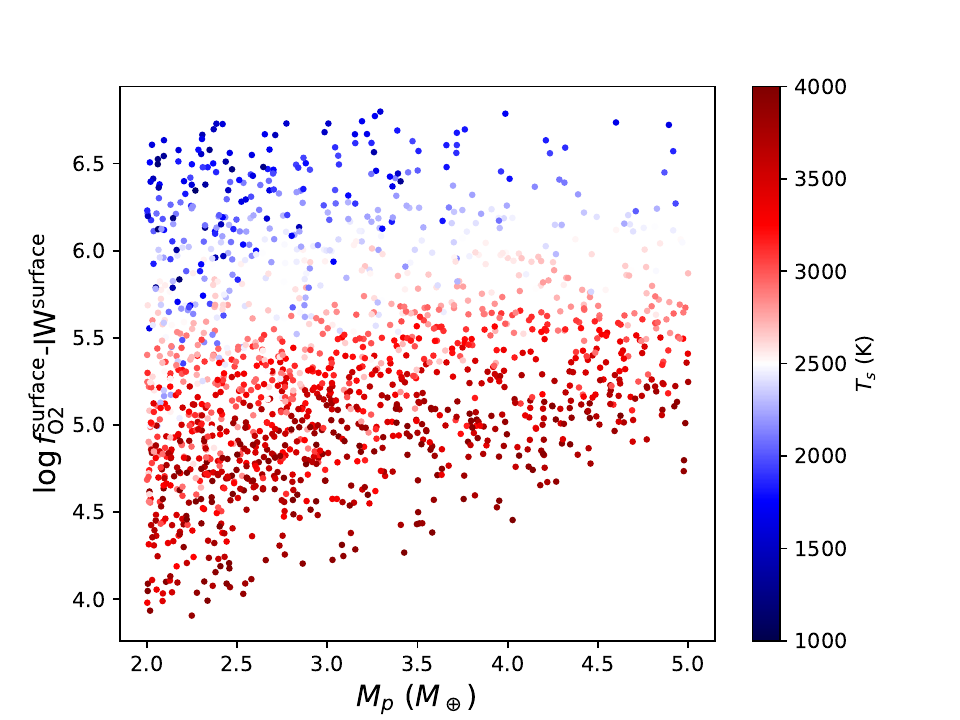}
\includegraphics[width=\columnwidth]{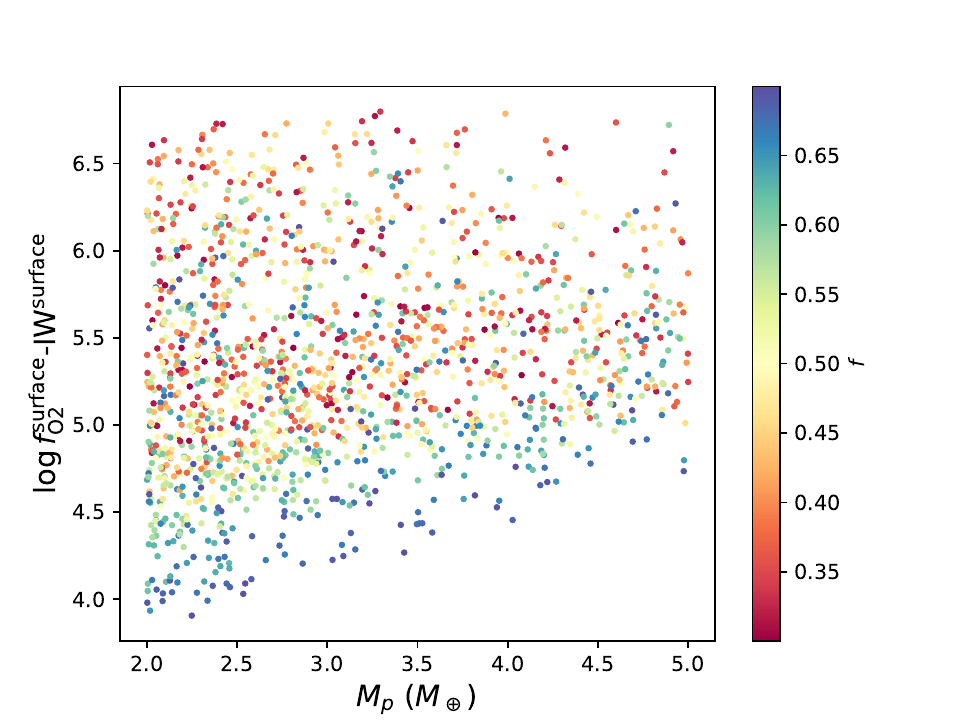}
\end{center}
\vspace{-0.1in}
\caption{Oxygen fugacities at the core-mantle boundary (top row) and surface of the mantle (bottom row) for a synthetic population of sub-Neptunes as functions of the planetary mass.  Top row: $f_{\rm O_2}^{\rm CMB}$ versus planetary mass and displaying $x$ (top left panel) and $f$ (top right panel) in color.  Bottom row: $f_{\rm O_2}^{\rm surface}$ versus planetary mass and displaying $T_s$ (bottom left panel) and $f$ (bottom right panel) in color.}
\vspace{0.2in}
\label{fig:sub-Neptunes}
\end{figure*}

\cite{ro21} previously simulated a synthetic population of sub-Neptunes by randomly generating distributions of $M$, $\rho$, atmospheric masses and orbital periods.  Each object was subjected to 3 Gyr of photo-evaporation driven by extreme X-ray and ultraviolet (XUV) radiation from its star.  It was demonstrated that the distribution peaks at $M \approx 4 M_\oplus$ \citep{ro21}.  Most of the photo-evaporation occurs during the first $\sim 100$ Myr years of stellar evolution as the XUV radiation from Sun-like stars diminishes exponentially after this age \citep{owen19}.  Only samples consistent with the observed radius distribution are retained, implying that such a synthetic population is, by construction, consistent with the astronomical observations.  We apply several cuts and select a sub-sample of this synthetic population; see Appendix \ref{append:ro21} for more details.

The use of this synthetic sub-Neptune population informs most of the parameters in our structure model.  Specifically, $R$, $M$, $\rho$, $T_s$ and $P_s$ are no longer free parameters of our model.  The planetary mass $M_p$ and radius $R_p$ are also outcomes of the \cite{ro21} calculations.  We again assume $\rho_c = 10$ g cm$^{-3}$.  The remaining free parameter is the core mass fraction, which we uniformly and randomly sample between $f=0.3$ and 0.7.

Figure \ref{fig:tp_profiles} shows examples of temperature and pressure profiles from our synthetic sub-Neptune population.  Also shown are the corresponding oxygen fugacity profiles, which are computed by assuming $f=0.3$.  Generally, the oxygen fugacity increases by about 6 orders of magnitude from the core-mantle boundary to the surface of the mantle.  Assuming it to have a constant mantle value is a poor approximation.

Figure \ref{fig:sub-Neptunes} shows our calculations for the oxygen fugacities at the core-mantle boundary ($f_{\rm O_2}^{\rm CMB}$) and surface of the mantle ($f_{\rm O_2}^{\rm surface}$) for the synthetic sub-Neptune population.  Consistent with the theoretical trends elucidated in Figure \ref{fig:fugacity_behavior} and Section \ref{subsect:fO2_behavior}, the variation in oxygen fugacity at the core-mantle boundary is set by the ratio of abundances of ferric to ferrous iron ($x$).  For a given planetary mass, higher values of the core mass fraction $f$ correspond to less massive mantles, lower $P_{\rm CMB}$ and thus lower $x$.  The trend of decreasing $\log f_{\rm O_2}^{\rm CMB} - \mbox{IW}^{\rm CMB}$ with planetary mass is driven by the increasing core-mantle boundary pressure, which increases $x$ (see equation [\ref{eq:fo2_cmb}]).

At the surface of the mantle, the oxygen fugacity is strongly influenced by the surface temperature for a given planetary mass.  Higher values of $T_s$ correspond to lower values of $\log f_{\rm O_2}^{\rm surface} - \mbox{IW}^{\rm surface}$.  The dependence of the surface oxygen fugacity on $f$ is masked by this temperature effect.  Setting $f$ to a fixed value does not alter any of these trends and conclusions (not shown).  The trend of increasing $\log f_{\rm O_2}^{\rm surface} - \mbox{IW}^{\rm surface}$ with planetary mass is again driven by the increasing core-mantle boundary pressure, which increases $x$ (see equation [\ref{eq:fo2_surface}]).

At face value, our calculations in Figure \ref{fig:sub-Neptunes} predict highly oxidized mantle surfaces for sub-Neptunes.  However, this does not account for the chemical equilibration between the oxygen fugacity and the hydrogen-dominated atmosphere that sits above the mantle, which is beyond the scope of the current study.

\section{Discussion}
\label{sect:discuss}

\subsection{Comparison to previous studies}
\label{subsect:comparison}

\begin{figure*}[!ht]
\begin{center}
\includegraphics[width=\columnwidth]{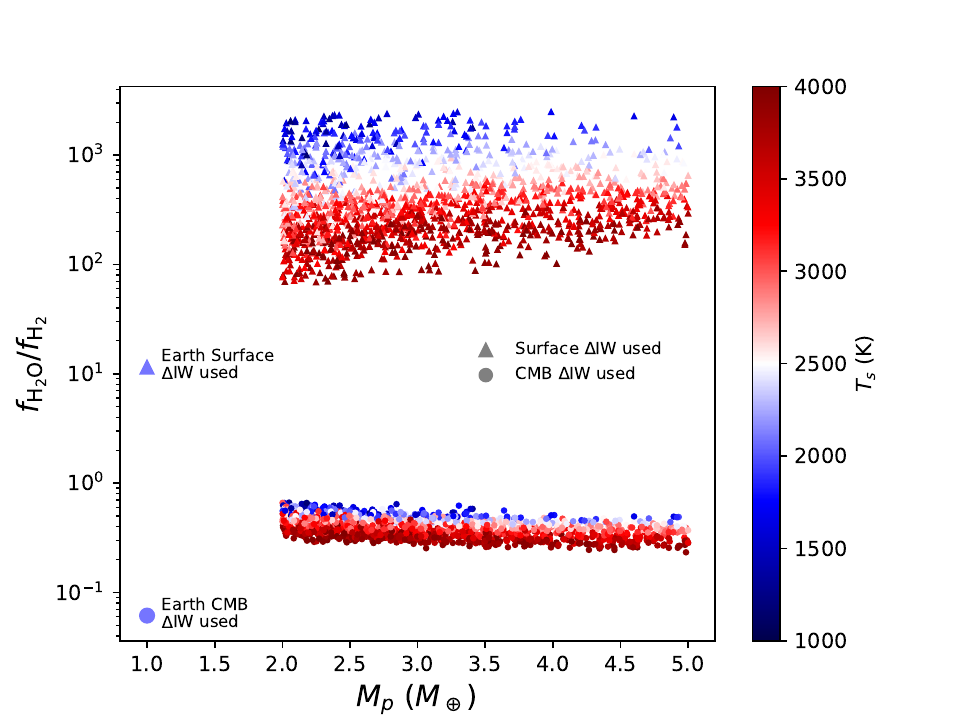}
\includegraphics[width=\columnwidth]{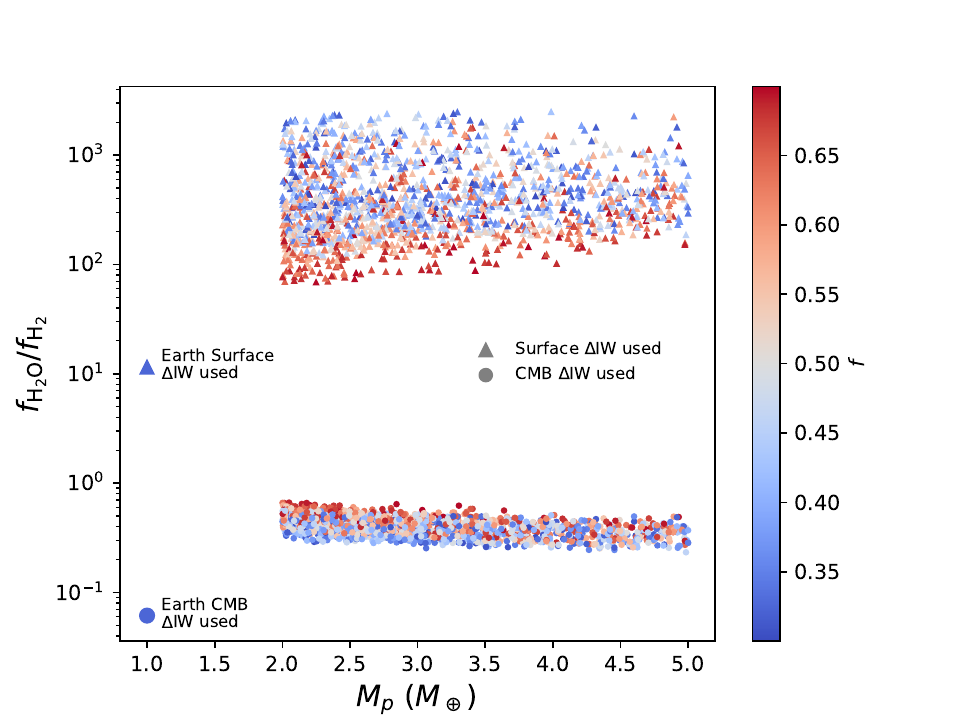}
\includegraphics[width=\columnwidth]{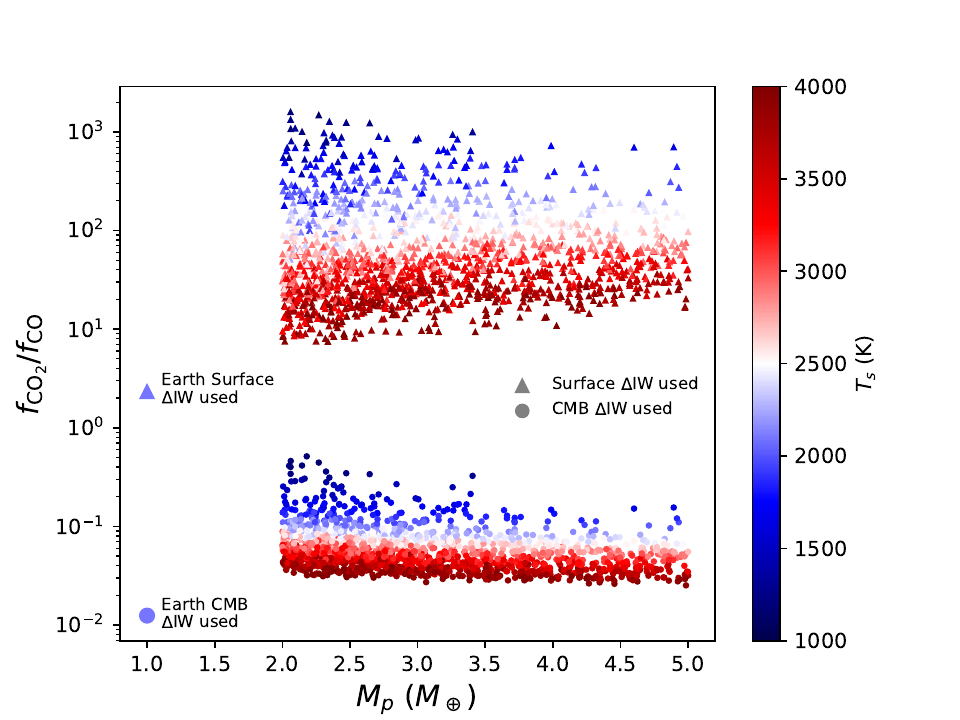}
\includegraphics[width=\columnwidth]{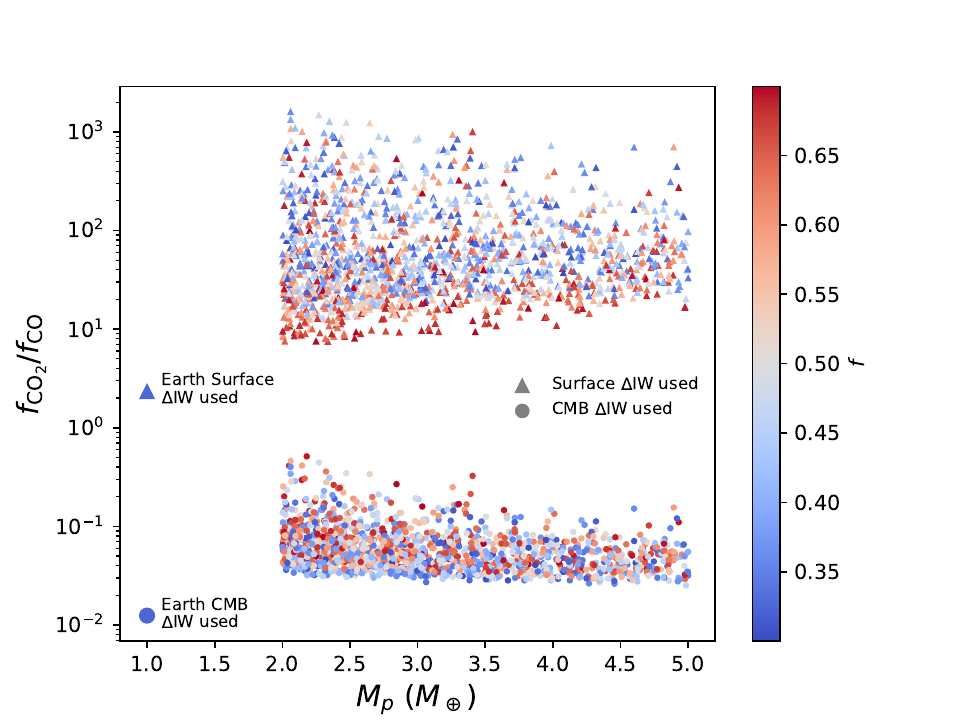}
\end{center}
\vspace{-0.1in}
\caption{Ratio of fugacities if the oxygen fugacity at the core-mantle boundary (circles) vs. mantle surface (triangles) is used.  The correct calculations use $f_{\rm O_2}$ values associated with the latter.  Top row: ratio of water to hydrogen fugacities.  Bottom row: ratio of carbon dioxide to carbon monoxide fugacities.  The left and right columns show the mantle surface temperature and core mass fraction in color, respectively.  For comparison, we display the corresponding values for the Earth benchmark (see Section \ref{sec:benchmark} for details).  In all of the panels, we have used $\Delta\mbox{IW} \equiv \log{f_{\rm O_2}} - \mbox{IW}$.}
\vspace{0.2in}
\label{fig:implications}
\end{figure*}

In the context of the current study, there are three categories of previous studies to compare to.  The first are papers that treat the mantle-surface oxygen fugacity as a free parameter.  These include the work of \cite{guimond21}, \cite{liggins22}, \cite{bower22}, \cite{nicholls24}, \cite{shorttle24}, \cite{th24}, \cite{bower25} and \cite{heng25}.  \cite{kl26} do not explicitly compute the oxygen fugacity and instead represent the redox state of the magma ocean by a parametrized atmospheric water abundance.  A weakness of a parametrized oxygen fugacity is that its value may not be accurately related to the bulk properties of the exoplanet.

The second category are papers that explicitly calculate an oxygen fugacity gradient across the mantle.  Such papers remain rare in the exoplanet literature at the time of writing of the present paper.  Our literature search reveals only the study of \cite{maurice24}, who investigated magma oceans on lava worlds.

The third category are papers that calculate a single oxygen fugacity for the entire mantle.  The work of \cite{sy22}, \cite{young23}, \cite{misener23}, \cite{rogers24} and \cite{werlen25} used the same global chemical equilibrium model that considered a mantle with a single temperature and pressure and no oxygen fugacity gradient across it.  Other studies such as \cite{kite20}, \cite{seo24}, \cite{cherubim25} and \cite{ito25} computed or estimated a single value of the oxygen fugacity at the surface of the mantle or its interface with the atmosphere.  The findings in the current study may modify the conclusions of these papers.  

Figure \ref{fig:implications} illustrates the implications of ignoring the oxygen fugacity gradient in the mantle.  If the oxygen fugacity at the core-mantle boundary is assumed to hold throughout the mantle, then the ratio of outgassed water to hydrogen\footnote{Note that this is the outgassed hydrogen not taking into account the primordial hydrogen atmosphere of the sub-Neptune.} fugacities is under-estimated by about 2 to 3 orders of magnitude.  For the ratio of CO$_2$ to CO fugacities, it is under-estimated by about 2 to 4 orders of magnitude.  A caveat is that our model only includes iron and oxygen.  The inclusion of silicates would decrease the oxygen fugacity at the core-mantle boundary and hence its value at the mantle surface, but we expect the difference in oxygen fugacities between them to hold.  In Figure \ref{fig:implications}, the entries associated with the Earth benchmark hint at this outcome.

\subsection{Implications for future work}  

The structure and thermodynamic models of the current study set the stage for a global model that calculates the oxygen fugacity profile of the mantle given the core mass fraction.  The predicted mantle-surface oxygen fugacity is then used to inform an outgassing model such as the ones developed by \cite{th24} and \cite{heng25}.  Such a global model would make comparable, first-order investments in different aspects of the physics and chemistry: including non-ideal gas behavior in the atmosphere and non-ideal mixing of melt and core components; silicon-bearing species, such as silane (SiH$_4$), in the gaseous phase \citep{charnoz23,misener23,ito25}; iron, silicon, magnesium and oxygen in the melt composition; and a treatment for core-atmosphere interfaces that become supercritical at high temperatures \citep{rogers25}.

There are chemical feedbacks that may be important for sub-Neptunes.  While the speciation of iron and its pressure and temperature dependences exert a dominant control over the oxygen fugacity across a magma ocean, other elements like hydrogen, carbon and silicon can further influence its values at the atmosphere-magma ocean interface and core-mantle boundary.  If the oxidizing magma ocean surfaces, as predicted in the current study, come into contact with a hydrogen-rich atmosphere, then the water produced would dissolve into the magma ocean and dilute both ferrous and ferric iron in the melt.  Iron oxides in silicate melts may be reduced by hydrogen to metallic iron, thus contributing to the growth of the iron core \citep{kite20}.  This will in turn modify the temperature and pressure at the core-mantle boundary and thus its $f_{\rm O_2}$ value.  Dissolved carbon, hydrogen and SiO$_2$ in a magma ocean can react with the iron core to form C-Si-H-O-Fe alloys (e.g., \citealt{young23}), likely reducing the activity of iron in the core and thus increasing $f_{\rm O_2}$ at the core-mantle boundary. 

Future work should elucidate which of these effects are dominant versus subordinate in different types of exoplanets using a hierarchy of models.


\vspace{0.2in}
{\scriptsize MT developed the mathematical formalism, performed the numerical calculations, invented the fast semi-analytical method for computing the volume integral and co-wrote the manuscript.  KH designed the scientific direction of the manuscript, led its writing, checked the mathematical formalism, performed a reproducibility check using Claude Code (model: \texttt{Opus 5.5}) and conducted fact-checking.  MT and KH iteratively designed and produced the figures together.  MLN reviewed the formalism and equations, and checked the manuscript as part of her doctoral training. FG and SJM engaged in formal analysis, reviewing and editing of the manuscript.  Generative artificial intelligence was not used to write a single word of this manuscript. MT, KH, FG, MLN and SJM acknowledge partial financial support from the European Research Council (ERC) Geoastronomy Synergy Grant (grant number 101166936; PIs: Gaillard, Heng and Mojzsis).}

\appendix

\section{Synthetic population of sub-Neptunes}
\label{append:ro21}

\begin{figure}[!ht]
\begin{center}
\vspace{0.2in} 
\includegraphics[width=0.49 \columnwidth]{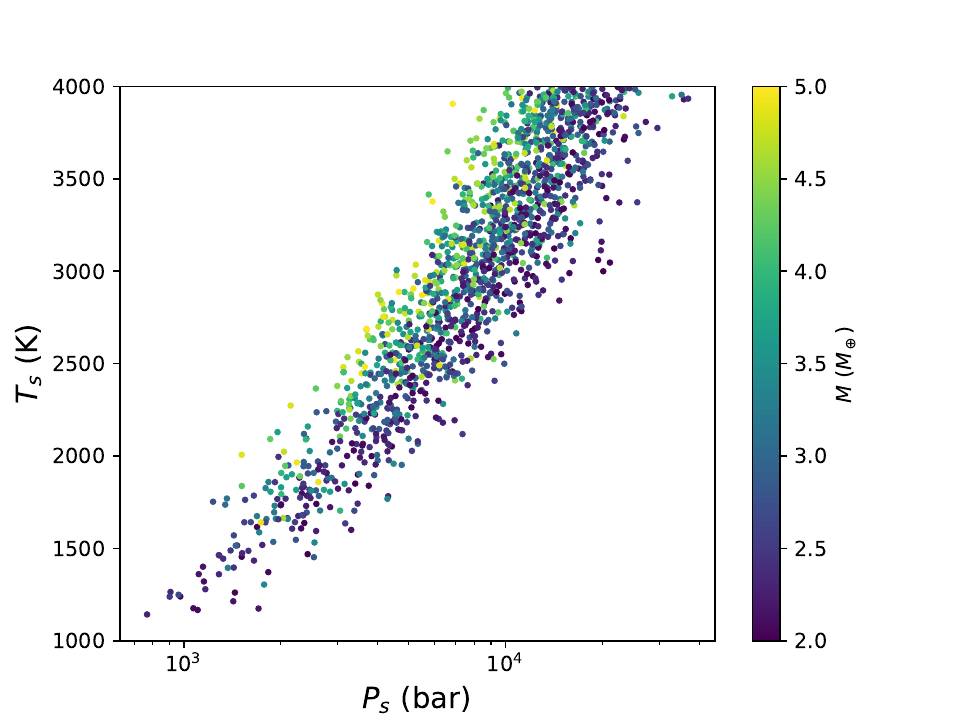}
\includegraphics[width=0.49\columnwidth]{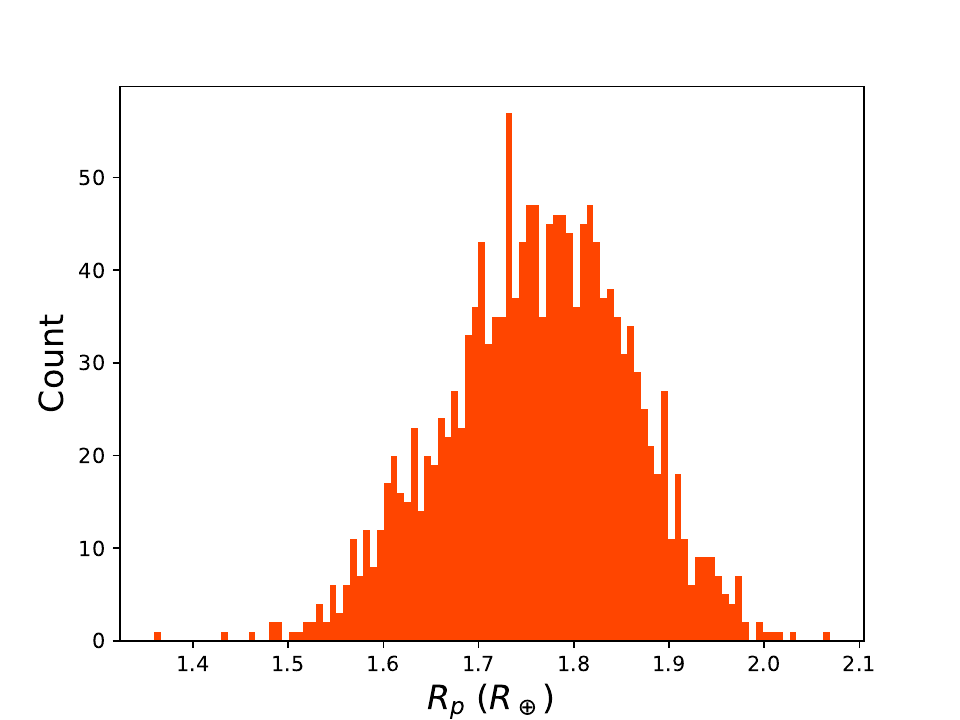}
\includegraphics[width=0.49\columnwidth]{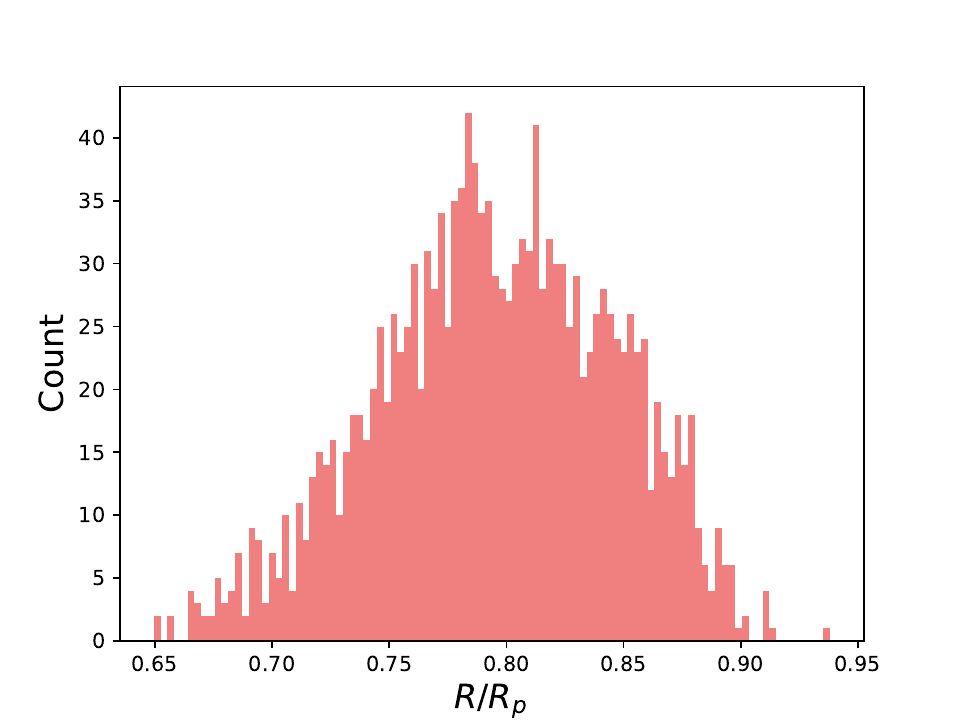}
\includegraphics[width=0.49\columnwidth]{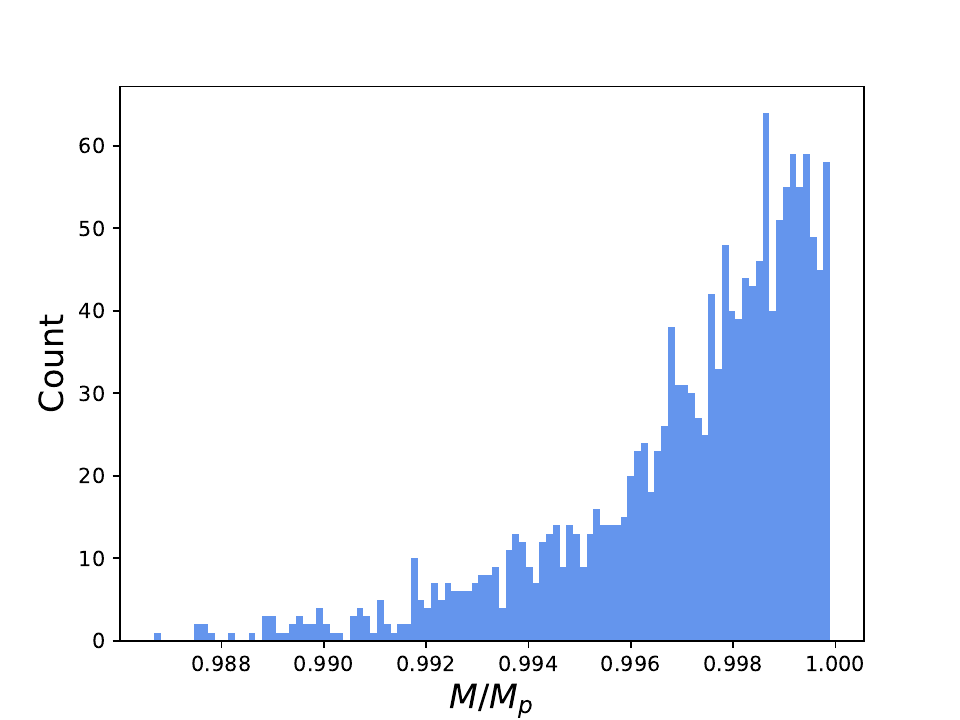}
\includegraphics[width=0.49\columnwidth]{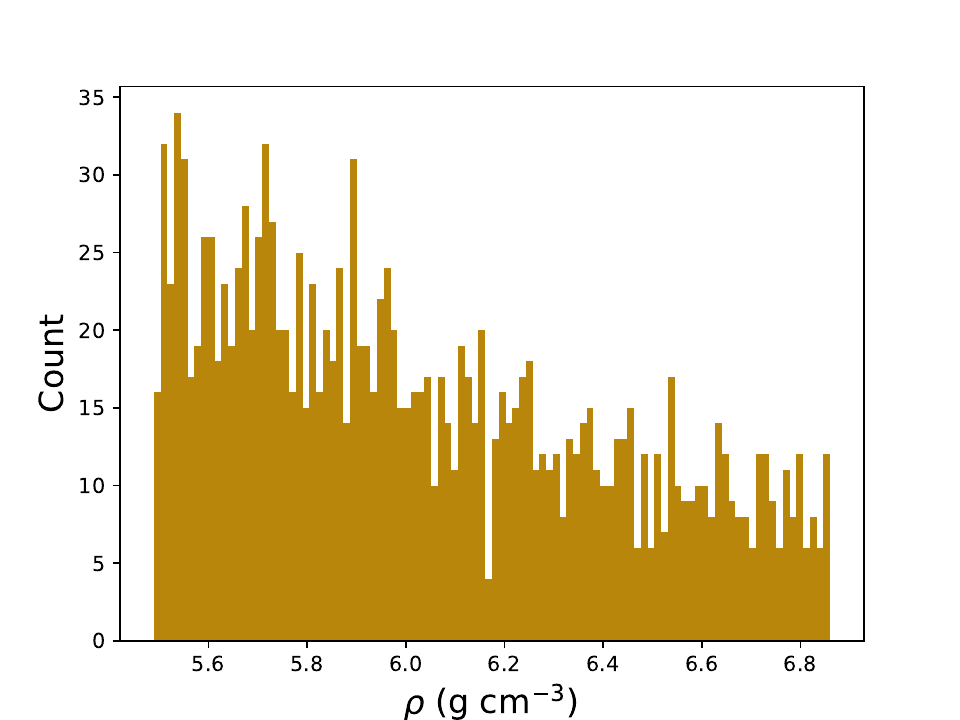}
\includegraphics[width=0.49\columnwidth]{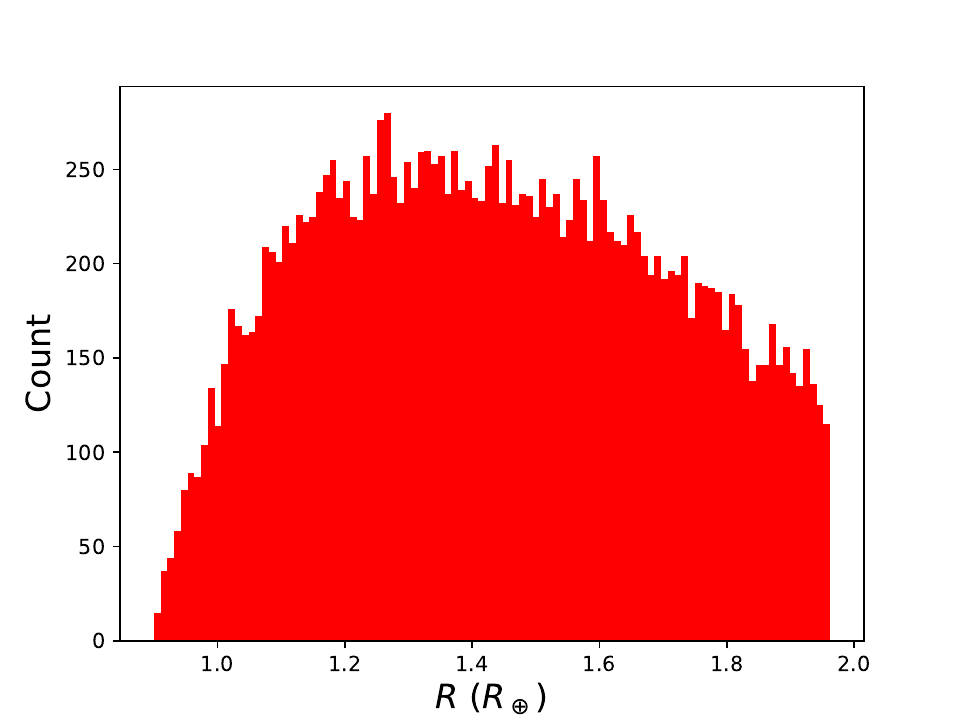}
\end{center}
\caption{Sub-selection of synthetic population of sub-Neptunes originally generated by \cite{ro21}.  The distribution of temperatures and pressures at the surfaces of the mantles are shown in the top left panel.  The histogram distributions of $R_p$ (top right panel), ratio of $R/R_p$ (middle left panel), ratio of $M/M_p$ (middle right panel), $\rho$ (bottom left panel) and $R$ (bottom right panel) are shown.}
\label{fig:ro21}
\end{figure}

We apply several cuts to obtain a sub-selection of the synthetic population of small exoplanets originally calculated by \cite{ro21}: $2 < M_p/M_\oplus < 5$, $R_p < 4 R_\oplus$ and $T_s < 4000$ K.  The last criterion is applied in order to avoid sub-Neptunes where the interface between the mantle and atmosphere becomes supercritical \citep{rogers25}.  After applying these cuts, we end up with a population of 1555 sub-Neptunes.  The planetary mass $M_p$ includes both the hydrogen-dominated atmosphere and the rocky portion of the sub-Neptune.  In our models, the rocky portion (with a mass $M$ and radius $R$) consists of the pure iron core and mantle, but such a refinement is absent from the models of \cite{ro21}.  The calculations in Figure \ref{fig:ro21} were implicit in the results presented by \cite{ro21}, but not explicitly shown in any of their published figures.  They demonstrate that $R/R_p \approx 0.8$, $M_p \approx M$ and $\rho \approx 6$ g cm$^{-3}$.  The same synthetic population was used for the calculations of \cite{heng25}.

\section{Computing the Gibbs free energies}
\label{append:gibbs}

\subsection{Iron-w\"{u}stite buffer} \label{sec:IW}
Assuming the rocky body in this study is in a magma ocean state, the liquid IW buffer, i.e., pure liquid Fe and FeO in reaction \eqref{eq:reaction1}, is adopted. The corresponding $G_{\rm FeO}(P, T)$ and $G_{\rm Fe}(P, T)$ terms in equation \eqref{eq:IW} are calculated based on \cite{komabayashi14}. The $G_{\rm O_2}$ term is calculated based on \cite{th24}, which is the same as \cite{hirschmann22} when calculating the liquid IW buffer.

According to \cite{komabayashi14}, the $G_i(P, T)$ term (where $i=$ FeO or Fe) is given by
\begin{equation}
G_i(P, T) = G_i(P_0,T) + \int_{P_0}^{P} V_i(P', T) dP',
\label{eq:IW_gibbs}
\end{equation}
where $G_i(P_0,T)$ is the Gibbs free energy at the reference pressure $P_0$ and temperature $T$ of interest, and is calculated using the fitting function
\begin{equation}
G_i(P_0,T) = A_i + B_i T + C_i T \ln T + D_i T^2.
\label{eq:IW_gibbs_1bar}
\end{equation}
The values of the fitting coefficients $A_i$, $B_i$, $C_i$ and $D_i$ are listed in Table \ref{tab:IW_gibbs}, and the calculated Gibbs free energies are in physical unit of J mol$^{-1}$. 

\begin{table*}[!ht]
\centering
\caption{Coefficient values for equation \eqref{eq:IW_gibbs_1bar}, taken from \cite{komabayashi14}}
\label{tab:IW_gibbs}
\begin{tabular}{lcccc}
\hline\hline
$i$ & $A_i$ & $B_i$ & $C_i$ & $D_i$ \\
\hline
Liquid Fe & $-9{,}007.3402$ & $290.29866$ & $-46$ & $0$ \\
Liquid FeO & $-245{,}310$ & $231.879$ & $-46.12826$ & $-0.0057402984$ \\
\hline
\end{tabular}
\end{table*}

In equation \eqref{eq:IW_gibbs}, $V_i(P', T)$ is the molar volume of species $i$ at pressure $P'$ and temperature $T$, which is fitted by \cite{komabayashi14} using the Vinet equation of state:
\begin{equation}
P_{298} = 3\widetilde{K}_0 w^{-2}(1-w)
\exp\left[\frac{3}{2}(\widetilde{K}_0' - 1)(1-w)\right],
\label{eq:Vinet}
\end{equation}
where $w = (V_i(P,298\ \mathrm{K})/\widetilde{V}_{i,0})^{1/3}$. $P_{298}$ is the pressure of species $i$ at $T=298$ K, $\widetilde{K}_0$ is the isothermal bulk modulus, $\widetilde{K}_0'$ is the pressure derivative of $\widetilde{K}_0$, and $\widetilde{V}_{i,0} = V_i(P_0,298\ \mathrm{K})$. Equation \eqref{eq:Vinet} allows us to solve for $V_i(P,298\ \mathrm{K})$. To account for thermal expansion above 298 K, \cite{komabayashi14} used the Anderson-Gr{\"u}neisen parameter at $P_0$, which is denoted by $\delta_{i, 0}$ \citep{aa94, wood93}:
\begin{equation}
\frac{\alpha_i (P, 298\ \mathrm{K})}{\alpha_{i, 0}}
= \exp\left[-\frac{\delta_{i, 0}}{\kappa}\left(1-w^{3\kappa}\right)\right],
\label{eq:delta_0}
\end{equation}
where $\alpha_i (P,298\ \mathrm{K})$ is the thermal expansivity of species $i$, $\alpha_{i,0} = \alpha_i(P_0,298\ \mathrm{K})$, and $\kappa$ is a dimensionless constant. All parameters involved are tabulated in Table \ref{tab:Vinet}. In practice, given a pressure $P$, $w$ is first solved from equation \eqref{eq:Vinet}, and then the thermal expansion coefficient $\alpha_i (P,298\ \mathrm{K})$ is calculated from equation \eqref{eq:delta_0}. The molar volume $V_i(P, T)$ is then calculated as:
\begin{equation}
V_i(P, T) = V_i(P,298\ \mathrm{K})
~\exp\left[\alpha_i(P,298\ \mathrm{K})(T-298)\right].
\end{equation}
Given $V_i(P, T)$, the integral in equation \eqref{eq:IW_gibbs} is evaluated numerically to obtain $G_i(P, T)$.

\begin{table*}[!ht]
\centering
\caption{Parameters for calculating molar volumes of liquid Fe and FeO, taken from \cite{komabayashi14}}
\label{tab:Vinet}
\begin{tabular}{lcccccc}
\hline\hline
Phase & $\widetilde{V}_0$ (cm$^3$ mol$^{-1}$) & $\widetilde{K}_0$ (GPa) & $\widetilde{K}_0'$ & $\alpha_0$ ($10^{-5}$ K$^{-1}$) & $\delta_0$ & $\kappa$\\
\hline
Liquid Fe & $6.88$ & $148$ & $5.8$ & $9$ & $5.1$ & 0.56\\
Liquid FeO & $13.16$ & $128$ & $3.85$ & $4.7$ & $4.5$ & 1.4\\
\hline
\end{tabular}
\end{table*}

\subsection{Ferric-ferrous iron buffer}\label{sec:reaction2}
Ideally, the same recipe in Section \ref{sec:IW} of calculating $G_{\rm FeO}$ can be used in equation \eqref{eq:fO2_toy} for the reaction $\mbox{FeO} + 1/4 \mbox{O}_2 \longleftrightarrow \mbox{FeO}_{1.5}$. However, such a recipe does not exist for $G_{\rm FeO_{1.5}}$. To ensure accuracy and consistency, we adopt the approach of \cite{deng20}, which essentially converts Gibbs free energies of all species to the change of Gibbs free energy for reaction \eqref{eq:reaction2}:
\begin{equation} \label{eq:reaction2_gibbs}
    G_{\rm FeO_{1.5}} - G_{\rm FeO} - \frac{1}{4} G_{\rm O_2} = \Delta_r G(P_0,T) + \int_{P_0}^{P} \Delta V(P', T) dP',
\end{equation}
where $\Delta V(P, T) = V_{\rm FeO_{1.5}}(P, T) - V_{\rm FeO}(P, T)$, and $\Delta_r G(P_0,T)$ is fitted according to:
\begin{equation}
\Delta_r G(P_0,T) = \beta_0 + \beta_1T + \beta_2T \ln T + \beta_3T^2 + \beta_4T^{-1} + \beta_5T^{0.5}.
\end{equation}
$T$ in the preceding equation is temperature in K, $\Delta_r G(P_0,T)$ is in J mol$^{-1}$. The various fitting coefficients have the values $\beta_0=-3.310\times10^5$, $\beta_1=-190.379$, $\beta_2=14.785$, $\beta_3=-1.649\times10^{-3}$, $\beta_4=9.348\times10^6$ and $\beta_5=1.077\times10^4$.

To calculate $\Delta V(P, T)$, \cite{deng20} conducted ab initio molecular dynamics simulations and fitted the volume data using the fitting function,
\begin{equation} \label{eq:eos-P}
    P(V,T) = P(V, T_{\rm ref}) + B_{\rm TH}(T - T_{\rm ref}),
\end{equation}
where $T_{\rm ref} = 3000$ K is a reference temperature and $P(V,T_{\rm ref})$ is expressed as a fourth-order Birch-Murnaghan equation of state,
\begin{equation} \label{eq:eos-P-V-T0}
    \begin{split}
        P(V, T_{\rm ref}) = & \frac{V_0^{2/3}}{3V^{5/3}} \left\{ 3V_0P_0 + \frac{3V_0(3K_0 - 5P_0)}{2} \left[ \left(\frac{V_0}{V}\right)^{2/3} - 1 \right] \right. + \frac{3V_0(9K_0K'_0 - 36K_0 + 35P_0)}{8} \left[ \left(\frac{V_0}{V}\right)^{2/3} - 1 \right]^2 \\
                            & + \frac{3V_0(9K_0^2K''_0 + 9K_0(K'_0)^2 - 63K_0K'_0 + 143K_0 - 105P_0)}{16} \left. \left[ \left(\frac{V_0}{V}\right)^{2/3} - 1 \right]^3 \right\}.
    \end{split}
\end{equation}
The thermal pressure coefficient $B_{\rm TH}$ in equation \eqref{eq:eos-P} is expressed as
\begin{equation} \label{eq:eos-BTH}
    B_{\rm TH}(V) = \frac{1}{1000}\left[ a - b \left(\frac{V}{V_0}\right) + c \left(\frac{V}{V_0}\right)^2 \right].
\end{equation}
In Equation \eqref{eq:eos-P-V-T0}, $K_0$, $K'_0$, $K''_0$ are the bulk modulus, its first and second derivatives with respect to pressure, respectively; $V_0$ is the reference volume at $P=P_0$ and $T=T_{\rm ref}$; $a$, $b$, and $c$ are parameters fitted by \cite{deng20} and adopted by \cite{hirschmann22} and \cite{zhang24}. Subsequent lab experiments by \cite{zhang24} yielded data that were fitted to the same function in equation \eqref{eq:eos-P-V-T0} to obtain a new set of parameter values; both sets are tabulated in Table \ref{tab:eos-BM4}. We use the latest parameter values from \cite{zhang24} in our calculations except when computing the Solar System benchmarks of \cite{deng20}.
\begin{table*}[!ht]
\centering
\caption{Parameter values for the equation of state of liquid FeO and FeO$_{1.5}$ (equations \ref{eq:eos-P} to \ref{eq:eos-BTH})}
\label{tab:eos-BM4}
\begin{tabular}{lcccc}
\hline\hline
Parameter\footnote{In fact, all these parameters are for calculating the volumes of liquid Mg$_{14}$Fe$_2$Si$_{16}$O$_{48}$ and Mg$_{14}$Fe$_2$Si$_{16}$O$_{49}$, and their volume difference is $2[V_{\rm FeO_{1.5}}(P, T) - V_{\rm FeO}(P, T)]$, which is the quantity of interest. See \cite{deng20}}. & \multicolumn{2}{c}{D20\footnote{Unrounded parameter values from \citet{hirschmann22}, who states that they are sourced from \citet{deng20}; they therefore differ slightly from the rounded values listed in the first two rows of Supplementary Table 1 of \citet{deng20}.}} & \multicolumn{2}{c}{Zh24\footnote{``Fit 1" from \citet{zhang24}, where only $K_0$ and $K'_0$ were refitted; all other parameter values ($V_0$, $K''_0$, $a$, $b$, and $c$) are those of the D20 columns, i.e., from \citet{hirschmann22}.}} \\
\cline{2-3} \cline{4-5}
(unit\footnote{Physical units for $a$, $b$, and $c$ are determined based on dimensional consistency in Equations (\ref{eq:eos-P}) and (\ref{eq:eos-BTH}). See supplementary Table 1 of \citet{deng20}.}) & FeO$_{1.5}$ & FeO & FeO$_{1.5}$ & FeO \\
\hline
$V_0$ (\AA$^3$ \footnote{Cubic angstrom per unit of Mg$_{14}$Fe$_2$Si$_{16}$O$_{48}$ or Mg$_{14}$Fe$_2$Si$_{16}$O$_{49}$.}) & 1204.764 & 1180.114 & 1204.764 & 1180.114 \\
$K_0$ (GPa) & 23.195 & 26.947 & 21.350 & 24.220 \\
$K'_0$ (1) & 3.216 & 2.803 & 3.626 & 3.382 \\
$K''_0$ (GPa$^{-1}$) & 0.009340 & 0.01231 & 0.009340 & 0.01231 \\
$a$ & 34.526 & 35.794 & 34.526 & 35.794 \\
$b$ & 68.644 & 71.103 & 68.644 & 71.103 \\
$c$ & 35.271 & 36.595 & 35.271 & 36.595 \\
\hline
\end{tabular}
\end{table*}

\subsection{Semi-analytical solution for the volume integral}
\label{append:volume_integral}

The volume integral in equation \eqref{eq:reaction2_gibbs} is expanded as
\begin{equation} \label{eq:v_expand}
\int_{P_0}^{P} \Delta V(P', T) dP' = \int_{P_0}^{P} [V_{\rm FeO_{1.5}}(P', T) - V_{\rm FeO}(P', T)] dP'.
\end{equation}
At any pressure along the integration path from $P_0$ to $P$, $V_{\rm FeO_{1.5}}(P, T)$ and $V_{\rm FeO}(P, T)$ have to be numerically inverted from the equation of state in Section \ref{sec:reaction2}. This is computationally expensive and motivates us to develop a fast, semi-analytical approach.

For either FeO or FeO$_{1.5}$, its EOS parameters in Table \ref{tab:eos-BM4} may be rewritten to form four new constants:
\begin{align}
    q_1 & = P_0, \notag                                                       \\
    q_2 & = \frac{1}{2}(3K_0 - 5P_0), \notag                                  \\
    q_3 & = \frac{1}{8}(9K_0K'_0 - 36K_0 + 35P_0), \notag                      \\
    q_4 & = \frac{1}{16}(9K_0^2K''_0 + 9K_0(K'_0)^2 - 63K_0K'_0 + 143K_0 - 105P_0).
\end{align}
Further letting $y = V(T, P)/V_0$, where $V_0 = V(P_0,T_{\rm ref})$, the equation of state in (\ref{eq:eos-P}) may be rewritten as
\begin{equation} \label{eq:bm4_rewritten}
        P(T, y) = q_1y^{-5/3} + q_2\left[y^{-7/3} - y^{-5/3}\right] + q_3y^{-5/3}\left[y^{-2/3} - 1\right]^2 + q_4y^{-5/3}\left[y^{-2/3} - 1\right]^3 + \frac{T-T_{\rm ref}}{1000}\left[a - by + cy^2\right].
\end{equation}
For $i = \rm FeO$ or $\rm FeO_{1.5}$, apply integration by parts to either of the two terms on the right side of equation \eqref{eq:v_expand}:
\begin{equation} \label{eq:volume_integral}
    \int_{P_0}^{P} V_i(T, P')\, dP' = V_i(T, P')P'\bigg|_{P_0}^{P} - \int_{V_i(P_0,T)}^{V_i(P,T)} P'(T, V_i)\, dV_i.
\end{equation}
For brevity, we will drop the subscript $i$ in the following, and it is understood that the derivation applies to either FeO or FeO$_{1.5}$.

Using equation \eqref{eq:bm4_rewritten} and applying $dV = V_0 ~dy$ to equation \eqref{eq:volume_integral} yields
\begin{equation} \label{eq:volume_integral_x}
    \int_{P_0}^{P} V(T, P')\, dP' = V(T, P')P'\bigg|_{P_0}^{P} - V_0\int_{y_l}^{y_u} P(T,  y)\ d\,y,
\end{equation}
where the lower bound $y_l = V(T,P_0)/V_0$ and the upper bound $y_u = V(T,P)/V_0$. Note that $V_0 = V(T_{\rm ref}, P_0)$, so we generally have $y_l \neq 1$. Substituting equation \eqref{eq:bm4_rewritten} into the second term of equation \eqref{eq:volume_integral_x}, one obtains
\begin{equation} 
    \begin{split}
        -V_0\int_{y_l}^{y_u} P(T,y)\,dy
         & = -V_0\bigg\{
        -\frac{3q_4}{8y^{8/3}} + \frac{-q_3/2 + 3q_4/2}{y^2}
        + \frac{-3q_1/2 + 3q_2/2 - 3q_3/2 + 3q_4/2}{y^{2/3}} \\
         & \quad
        + \frac{-3q_2/4 + 3q_3/2 - 9q_4/4}{y^{4/3}} + \frac{T-T_{\rm ref}}{1000}\left[ay - \frac{b}{2}y^2 + \frac{c}{3}y^3\right]
        \bigg\}\bigg|_{y_l}^{y_u}.
    \end{split}
\label{eq:integrand-P}
\end{equation}
The two terms in equation \eqref{eq:v_expand} may be evaluated separately using equations \eqref{eq:volume_integral_x} and \eqref{eq:integrand-P}. Only two numerical solves for $V(T,P)$ and $V(T,P_0)$ are needed for the volume integral of FeO and FeO$_{1.5}$ in equation \eqref{eq:v_expand}, which significantly accelerates the numerical calculation of Gibbs free energy change in equation \eqref{eq:reaction2_gibbs}.

\subsection{Limitations}

The fourth-order Birch–Murnaghan equation of state has no physically meaningful solution for $P=1$ bar and $T \ge 4060$ K.  The numerical root finder returns unconverged values that vary erratically with temperature and produce ``ringing" when attempting to generate oxygen fugacity profiles in this regime.  This limitation does not alter any of our major conclusions.

\section{More details on reproducing Solar System benchmarks} 
\label{append:benchmark}

To implement non-ideal mixing, the following term is added inside the parentheses of equation \eqref{eq:fO2_toy},
\begin{equation}
{\cal R}T\ln{\left(\frac{\gamma^{\rm melt}_{\rm FeO_{1.5}}}{\gamma^{\rm melt}_{\rm FeO}}\right)} = \sum_{j} X_j \left(W_{{\rm FeO_{1.5}}-j} - W_{{\rm FeO}-j}\right) + \left( X_{\rm FeO} - X_{\rm FeO_{1.5}} \right) W_{{\rm FeO}-{\rm FeO_{1.5}}},
\label{eq:gamma_ratio}
\end{equation}
where $\gamma^{\rm melt}_{\rm FeO_{1.5}}$ and $\gamma^{\rm melt}_{\rm FeO}$ are the activity coefficients of FeO$_{1.5}$ and FeO in the silicate melt, respectively. $X_j$ is the mole fraction of the $j$-th species of the other melt components, e.g., SiO$_2$, Al$_2$O$_3$, etc; see Supplementary Table 4 of \cite{deng20}.  $W_{i-j}$ denotes the interaction Margules parameter of components $i$ and $j$ in the melt and is tabulated in Supplementary Table 3 (Fit 3) of \cite{deng20}.

The total Fe content in the mantle of Earth, Mars and the Moon is taken from Supplementary Table 4 of \cite{deng20}.  Since the non-ideal mixing term in equation \eqref{eq:gamma_ratio} depends on $X_{\rm FeO}$ and $X_{\rm FeO_{1.5}}$, and thus indirectly on $x$, numerical iteration is required to solve for $x$ in equation \eqref{eq:fO2_toy}.

Some attention to detail is needed when evaluating the Gibbs free energies ($G_{\rm FeO_{1.5}}$ and $G_{\rm FeO}$) in equation \eqref{eq:fO2_toy}, because two sets of fitted parameters for the fourth-order Birch-Murnaghan equation of state are provided in \cite{deng20}: one is for a silicate melt with 12.5 mol\% iron content (first two rows of their Supplementary Table 1), and the other is for a silicate melt with 25 mol\% iron content (last two rows of the same table). Given estimates for the iron contents in the mantles of Earth, Mars and the Moon (see references listed in their Supplementary Table 4), we use 12.5 mol\% for Earth and the Moon and 25 mol\% for Mars when evaluating $G_{\rm FeO_{1.5}}$ and $G_{\rm FeO}$ (Appendix \ref{sec:reaction2}).

\begin{figure}[!ht]
\begin{center}
\vspace{0.2in} 
\includegraphics[width=0.6\columnwidth]{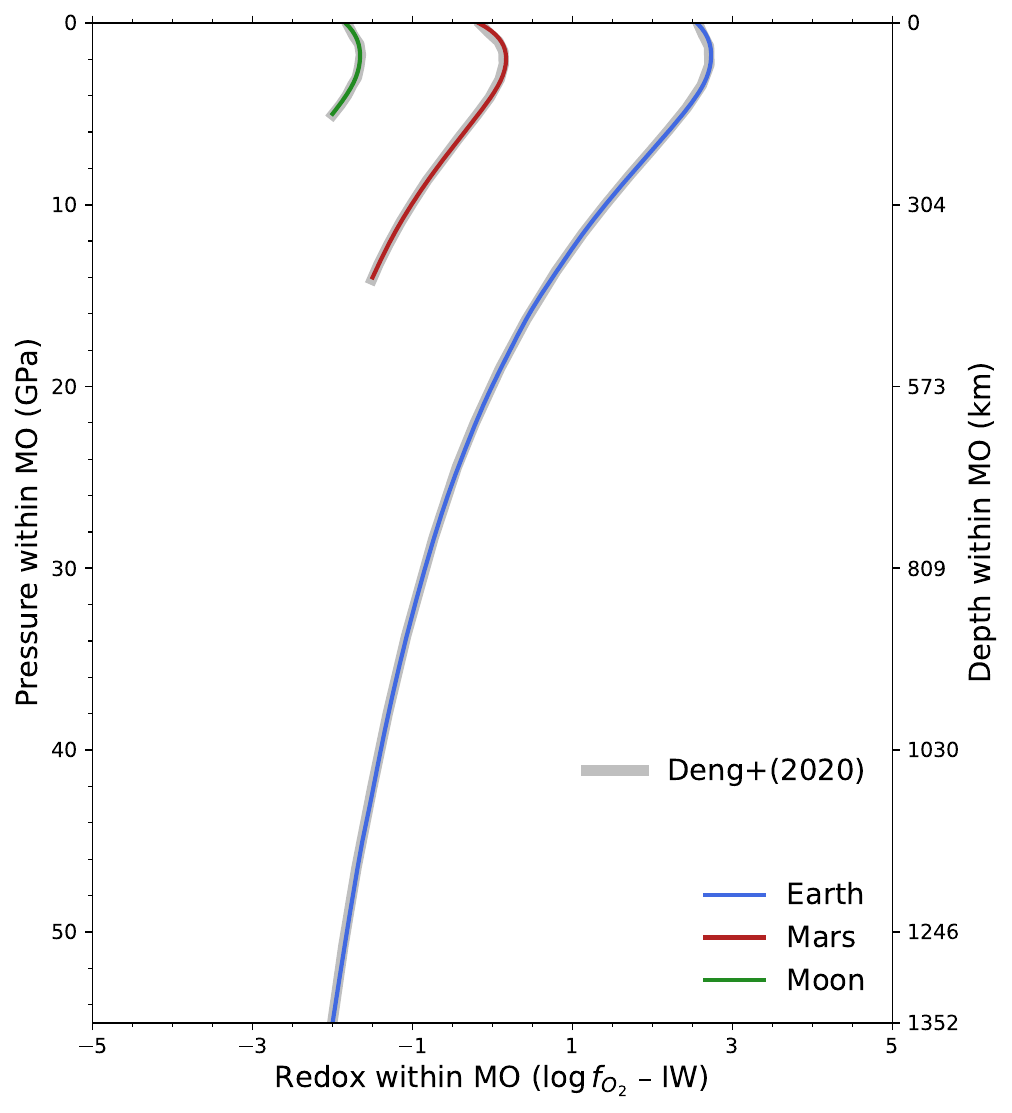}
\end{center}
\caption{Additional numerical check of the Solar System benchmarks using the \cite{deng20} thermal profile and our thermodynamic model.  The resulting oxygen fugacity profiles are shown as colored curves.  Shown for comparison are the oxygen fugacity profiles (gray curves) published by \cite{deng20}.  Note that the iron content associated with the equation of state are different for Earth and the Moon vs. Mars (see Appendix \ref{append:benchmark} text).  ``MO'' refers to ``magma ocean".}
\label{fig:additional_check_benchmarks}
\end{figure}

As an additional sanity check, the thermal profile from \cite{deng20}, shown as the gray curve in the right panel of Figure \ref{fig:benchmark}, is digitized and used to compute the oxygen fugacity profiles using our thermodynamic model.  Figure \ref{fig:additional_check_benchmarks} demonstrates that the resulting oxygen fugacity profiles are identical to the ones reported by \cite{deng20}.

\label{lastpage}

\end{document}